\documentclass{article}

\usepackage{arxiv}

\usepackage[utf8]{inputenc} 
\usepackage[T1]{fontenc}    
\usepackage{hyperref}       
\usepackage{url}            
\usepackage{booktabs}       
\usepackage{amsfonts}       
\usepackage{amsmath}
\usepackage{nicefrac}       
\usepackage{microtype}      
\usepackage{lipsum}
\usepackage{graphicx}
\usepackage{array}
\usepackage[table]{xcolor}
\usepackage{booktabs}
\usepackage{xspace}
\usepackage{multirow}
\usepackage{pifont}
\usepackage{cleveref}
\usepackage{threeparttable}
\usepackage{graphicx}
\usepackage{caption}
\usepackage{subcaption}

\graphicspath{ {./images/} }

\usepackage{xcolor} 
\usepackage{soulutf8} 

\soulregister\textbf1        
\soulregister\emph1
\soulregister\footnote7      
\soulregister\cite7
\soulregister\ref7 
\soulregister\url7 

\def\false{false}

\newif\ifshowchanges

\def\finalversion{true} 
\def\finalcolor{true} 
\showchangestrue

\ifshowchanges
  
\else
  
\fi

\ifx\finalcolor\false
    \def\borincolor{blue}
    \def\carloscolor{olive}
    	
    \def\joaocolor{red}
    \def\filipecolor{magenta!80!black}
    \def\alonsocolor{violet}
    \def\mauriciocolor{green!40!black}
    \def\fernandocolor{red!60!black}
\else
    \def\borincolor{black}
    \def\carloscolor{black}
    	
    \def\joaocolor{black}
    \def\filipecolor{black}
    \def\alonsocolor{black}
    \def\mauriciocolor{black}
    \def\fernandocolor{black}
\fi

\ifx\finalversion\false
    \newcommand{\TODO}[1]{{\textcolor{red}{(TODO: #1)}}}
    \newcommand{\EB}[1]{{\bf \textcolor{\borincolor}{(EB: #1)}}}
    
    \newcommand{\EBADD}[1]{{\textcolor{\borincolor}{#1}}}
    \newcommand{\EBRM}[1]{{\textcolor{lightgray}{(#1)}}}

\else 
    \newcommand{\TODO}[1]{}
    \newcommand{\EB}[1]{}
    \newcommand{\EBADD}[1]{\textcolor{\borincolor}{#1}}
    
    \newcommand{\EBRM}[1]{}

\fi

\ifx\finalversion\false
    \newcommand{\MV}[1]{{\bf \textcolor{cyan}{(MV: #1)}}}
    
    \newcommand{\MVRM}[1]{{\textcolor{gray}{(#1)}}}
\else
    \newcommand{\MV}[1]{}
    \newcommand{\MVRM}[1]{}
\fi

\ifx\finalversion\false
    \newcommand{\ON}[1]{{\bf \textcolor{cyan}{(ON: #1)}}}
    
    \newcommand{\ONRM}[1]{{\textcolor{gray}{(#1)}}}
    
\else
    \newcommand{\ON}[1]{}
    \newcommand{\ONRM}[1]{}
\fi

\ifx\finalversion\false
    
    \newcommand{\CACO}[2]{{#1} {\bf \textcolor{\carloscolor}{+CA: #2+}}}
    
    \newcommand{\CARM}[1]{\textcolor{gray}{-#1-}} 

\else       

    \newcommand{\CACO}[2]{}
    
    \newcommand{\CARM}[1]{} 
     
\fi

\ifx\finalversion\false
    \newcommand{\JS}[1]{{\bf \textcolor{\joaocolor}{(JS: #1)}}}

    \newcommand{\JSRM}[1]{{\textcolor{lightgray}{(#1)}}}

\else 
    \newcommand{\JS}[1]{}

    \newcommand{\JSRM}[1]{}

\fi

\ifx\finalversion\false
    \newcommand{\FS}[1]{{\bf \textcolor{\filipecolor}{(FS: #1)}}}
    
    \newcommand{\FSRM}[1]{{\textcolor{\filipecolor}{\st{#1}}}} 
    
\else
    \newcommand{\FS}[1]{}
     
    \newcommand{\FSRM}[1]{}
    
\fi

\ifx\finalversion\false
    \newcommand{\AP}[1]{{\bf \textcolor{\alonsocolor}{(AP: #1)}}}
    
    \newcommand{\APRM}[1]{{\textcolor{\alonsocolor}{\st{#1}}}} 
    
\else
    \newcommand{\AP}[1]{}
     
    \newcommand{\APRM}[1]{}
    
\fi

\ifx\finalversion\false
    \newcommand{\MC}[1]{{\bf \textcolor{\mauriciocolor}{(MC: #1)}}}
    
    \newcommand{\MCRM}[1]{{\textcolor{\mauriciocolor}{\st{#1}}}}
    
\else
    \newcommand{\MC}[1]{}
    
    \newcommand{\MCRM}[1]{}
    
\fi

\ifx\finalversion\false
    \newcommand{\FM}[1]{{\bf \textcolor{\fernandocolor}{(FM: #1)}}}

    \newcommand{\FMRM}[1]{{\textcolor{lightgray}{(#1)}}}

\else 
    \newcommand{\FM}[1]{}

    \newcommand{\FMRM}[1]{}

\fi

\newcommand{\eg}{\emph{e.g.}\xspace}

\newcommand{\etal}{\emph{et al.}\xspace}
\newcommand{\cmark}{\ding{51}} 
\newcommand{\xmark}{\ding{55}} 

\newcommand{\fscore}{$f_1$-score\xspace}

\title{DeepRock: A Seismic Foundation Model Benchmark}

\author{
 Otávio Oliveira Napoli \\
 Instituto de Computação \\
 Universidade Estadual de Campinas (Unicamp) \\
 \texttt{otavio.napoli@ic.unicamp.br} \\
    \And
 João Seródio \\
 Instituto de Computação \\
 Universidade Estadual de Campinas (Unicamp) \\
 \texttt{jserodio@unicamp.br} \\
    \And
 Filipe Sampaio \\
 Instituto de Computação \\
 Universidade Estadual de Campinas (Unicamp) \\
 \texttt{} \\
    \And
 Marcos Freire \\
 Instituto de Computação \\
 Universidade Estadual de Campinas (Unicamp) \\
 \texttt{marcos.freire@ic.unicamp.br} \\
 \And
 Mauricio Cifuentes \\
 Instituto de Computação \\
 Universidade Estadual de Campinas (Unicamp) \\
 \texttt{} \\
    \And
 Alonso M. Pacheco \\
 Instituto de Computação \\
 Universidade Estadual de Campinas (Unicamp) \\
 \texttt{} \\
 \And
 Fernando G. Marques \\
 Instituto de Computação \\
 Universidade Estadual de Campinas (Unicamp) \\
 \texttt{} \\
  \And
  Gabriel A. T. Mendes
  \\
 Instituto de Computação \\
 Universidade Estadual de Campinas (Unicamp) \\
 \texttt{} \\
 \And
 Alan Souza \\
PETROBRAS, Rio de Janeiro, Brazil \\
 \texttt{} \\
  \And
  Daniel~Miranda \\
PETROBRAS, Rio de Janeiro, Brazil \\
 \texttt{} \\
    \And 
 Carlos A. Astudillo \\
 Instituto de Computação \\
 Universidade Estadual de Campinas (Unicamp) \\
 \texttt{castudillo@unicamp.br} \\
    \And
 Edson Borin \\
 Instituto de Computação \\
 Universidade Estadual de Campinas (Unicamp) \\
 \texttt{borin@unicamp.br} 
}

\begin{document}
\maketitle
\begin{abstract}


Recent advances in foundation models have transformed computer vision and natural language processing as well as seismic interpretation. However, the evaluation of seismic foundation models remains fragmented, with existing studies relying on heterogeneous datasets, preprocessing pipelines, train/validation/test partitions, evaluation metrics, and adaptation protocols. These inconsistencies hinder reproducibility, prevent fair comparison between methods, and make it difficult to quantify progress in transferable seismic representation learning.

We introduce DeepRock, a standardized benchmark for evaluating seismic foundation models across multiple active seismic interpretation tasks. DeepRock unifies representative datasets spanning segmentation and regression problems under consistent preprocessing, fixed data splits, standardized evaluation metrics, and reproducible adaptation protocols, including head-only optimization, full fine-tuning, and limited supervision scenarios. Beyond providing benchmark datasets, DeepRock establishes a common experimental framework for investigating representation quality, transferability, architectural design, and adaptation strategies across diverse seismic interpretation problems.

We perform a comprehensive technical validation using representative convolutional and transformer-based foundation models, demonstrating that the benchmark reliably distinguishes differences in representation quality and adaptation capability while providing reproducible reference baselines. By standardizing experimental methodology across tasks and models, DeepRock enables rigorous and transparent evaluation of future seismic foundation models and supports reproducible research in seismic interpretation.

To encourage community adoption and facilitate reproducibility, the complete benchmark, including datasets, preprocessing pipelines, evaluation protocols, baseline implementations, and experiment scripts, is publicly available at \url{https://github.com/discovery-unicamp/seismic-datasets}.

\end{abstract}


\section{Introduction}
\label{sec:introduction}

Seismic interpretation is the process of analyzing seismic data to infer the geomorphology, stratigraphy, composition, and organization of the Earth's subsurface.
It plays a fundamental role in geoscience applications such as oil and gas exploration, carbon storage, geothermal energy, and mineral prospecting by enabling the identification and characterization of geological structures including faults, horizons, salt bodies, channels, and depositional systems~\cite{schroeder2021qualitative,cox2020introduction}.
These interpretations are traditionally performed by geoscientists using seismic amplitude data alongside derived seismic attributes, such as coherence, curvature, spectral decomposition, and amplitude-versus-angle (AVA), which enhance specific structural or stratigraphic characteristics of the subsurface~\cite{schroeder2021qualitative,cox2020introduction}.

The scale of modern seismic surveys has increased dramatically over the past decades, evolving from early three-dimensional surveys containing hundreds of megabytes to present-day acquisitions routinely reaching hundreds of gigabytes or even terabytes~\cite{wang2018successful}.
As a consequence, manual interpretation has become increasingly expensive, time-consuming, and difficult to perform consistently.
These challenges have motivated extensive research on automated interpretation methods based on machine learning and computer vision~\cite{wang2018successful}.
Early approaches relied on handcrafted seismic attributes combined with conventional classifiers such as support vector machines and multilayer perceptrons, whereas recent deep learning methods learn hierarchical representations directly from seismic amplitude and have achieved remarkable performance across multiple tasks, including fault detection~\cite{wang2018successful,an2021deep}, salt body segmentation~\cite{wang2018successful,sheng2025seismic}, seismic facies segmentation~\cite{gutierrez2025performance,tolstaya2022deep}, and seismic attribute prediction~\cite{hecker2023computing}.

More recently, advances in large-scale pretraining have led to the emergence of foundation models capable of learning transferable representations from large and diverse datasets before being adapted to downstream tasks~\cite{sheng2023seismic,guo2025cross,si2024seisclip,sansal2025scaling,xinghao2026seismollm,sansal2025advances,bi2026adapting,cai2026seismicxm}.
Inspired by the success of Vision Transformers and large-scale self-supervised learning in computer vision, the geoscience community has begun developing Seismic Foundation Models (SFMs), with the goal of transferring knowledge between multiple seismic interpretation problems and reducing dependence on task-specific model design and extensive labeled datasets.

Despite this progress, the evaluation of seismic foundation models remains highly fragmented.
Existing studies employ different datasets, preprocessing pipelines, train--validation--test partitions, evaluation metrics, and adaptation protocols, often making direct comparison between methods impossible.
Furthermore, many works only evaluate a single downstream task or dataset, making it difficult to understand how well learned representations generalize across different interpretation problems.
Consequently, improvements reported in the literature frequently reflect differences in experimental methodology rather than genuine advances in model design or representation learning.
As seismic foundation models continue to emerge, the lack of a standardized and reproducible benchmark has become a major obstacle to measuring progress in the field.

To address this challenge, we introduce DeepRock, a unified benchmark for evaluating seismic foundation models across multiple interpretation tasks under standardized experimental protocols. 
DeepRock provides a common evaluation framework integrating representative datasets, standardized preprocessing pipelines, consistent train--validation--test splits, unified evaluation metrics, and reproducible adaptation protocols.
The benchmark spans both segmentation and regression problems and supports multiple adaptation settings, including head-only optimization, full fine-tuning, and limited supervision, enabling systematic investigation of representation quality, transferability and adaptation strategies across diverse seismic interpretation tasks.

Beyond providing datasets and baseline results, DeepRock is designed as a research platform for studying fundamental questions in seismic foundation model development.
By controlling the experimental methodology while varying architectures, pretrained representations, and adaptation protocols, the benchmark enables researchers to isolate the contribution of each component and perform fair comparisons across different model families.
It therefore facilitates investigations into questions such as which architectures transfer best across tasks, how much adaptation is required for different seismic problems, and how representation quality varies under different transfer-learning regimes.

To demonstrate the practicality of the proposed benchmark, we perform a comprehensive technical validation using representative convolutional and transformer-based foundation models available in the literature under all supported evaluation protocols.
The results show that DeepRock successfully discriminates between architectures and adaptation strategies while providing a reproducible basis for future comparisons.
We expect DeepRock to serve as a community benchmark that promotes reproducible research, accelerates the development of transferable seismic foundation models, and enables more rigorous evaluation of future methods.

\section{Seismic Foundation Models}
\label{sec:seismic-foundation-models}

Recent advances in large-scale pretraining have enabled foundation models that generalize across tasks and domains. Inspired by their success in computer vision, similar approaches are now being explored for seismic interpretation, leading to the emergence of Seismic Foundation Models.

Sheng \etal~\cite{sheng2025seismic} introduced the ``Seismic Foundation Model (SFM)'', a Vision Transformer pretrained using a masked autoencoding strategy on a large collection of unlabeled seismic images. 
The authors demonstrated that SFM can be adapted to multiple downstream tasks, including denoising, inversion, and facies segmentation, achieving competitive performance compared to architectures such as U-Net, DeepLabV3, and a supervised Vision Transformer. 
Their results suggest that large-scale pretraining in the seismic domain is beneficial. 
However, the experimental comparison is not fully balanced: only SFM benefits from large-scale pretraining, while the baseline architectures are trained from scratch for each task. 
Although the authors report results for a non-pretrained Vision Transformer, confirming the importance of pretraining, the absence of pretrained baselines for alternative architectures make difficult to note a clear distinction between gains arising from architectural design and those arising from pretraining itself.
Consequently, it remains difficult to assess whether SFM is superior as an architectural choice or primarily benefits from the availability of large-scale pretraining.
What is more, the lack of detailed description and code for data preprocessing makes it difficult to assess the artifacts of the data preparation process, which can significantly influence model performance and reproducibility.

Guo \etal~\cite{guo2025cross} proposed a different foundation model strategy based on adapting the DinoV2 Vision Transformer~\cite{oquab2023dinov2}, originally pretrained on natural images. 
Their work demonstrates that cross-domain transfer from large-scale natural image datasets can be effective for seismic interpretation tasks, including fault segmentation, salt body segmentation, and facies classification. 
The authors explore multiple adaptation strategies, including parameter-efficient fine-tuning methods such as LoRA, and report competitive results across tasks. 
Nevertheless, similar evaluation limitations arise. 
Comparisons are not conducted against alternative pretrained architectures under equivalent conditions, making it difficult to isolate the contribution of the proposed adaptation strategy. 
Moreover, the evaluation protocol selects the best configuration based on test-set performance, which can introduce bias and does not provide a rigorous assessment of generalization to unseen data or across tasks. 

Sansal \etal~\cite{sansal2025scaling} present a large-scale seismic foundation model based on a 660-million-parameter Vision Transformer pretrained with Masked Autoencoders (ViT-MAE) on 63 seismic surveys worldwide and demonstrate the effectiveness of the learned representations by fine-tuning the pretrained encoder for binary salt segmentation on reverse time-migrated seismic volumes from the Gulf of Mexico, South America, and Africa.
The resulting model achieved high IoU scores (about 93\%) on a held-out South American dataset and a bit slightly lower ones (about 83\%) on an out-of-domain African dataset, demonstrating strong cross-basin generalization comparable to state-of-the-art CNN-based approaches.
The authors also describe scalable data infrastructure and efficient 3D pretraining as key enablers for training foundation models beyond one billion parameters. However, the study evaluates the pretrained model on only a single downstream task (binary salt segmentation), does not publicly release the code, pretrained models, or datasets, and provides limited information about the downstream fine-tuning procedure, making reproduction and direct comparison with subsequent methods more challenging.

Based on the Segment Anything Model (SAM)~\cite{kirillov2023segment} and its natural-image pretraining, Bi \etal~\cite{bi2026adapting} propose a transfer-learning framework that adapts pretrained vision foundation models to seismic interpretation tasks. 
Their framework comprises three main components: 
(i) a bridge module that transforms seismic images into representations compatible with the pretrained model; 
(ii) a hybrid adaptation strategy that combines LoRA~\cite{hu2022lora} and prefix tuning~\cite{li2021prefix} to efficiently adapt the model while updating only a small fraction of its parameters; and 
(iii) a prompt module that provides contextual information from RGT maps or other seismic attributes to encode stratigraphic coherence and chronology and guide the model's predictions. 
The framework is evaluated on seismic facies segmentation, impedance inversion, and attribute regression (RGT estimation), showing competitive performance while fine-tuning only a small fraction of the model parameters.
However, the limited number of datasets and tasks considered may restrict the generalizability of these conclusions across the broader range of seismic interpretation problems, a limitation that this benchmark aims to address.

In addition to these works, foundational models have also been proposed for seismic waveform analysis, which is a different modality from seismic images.
SeisCLIP~\cite{si2024seisclip} proposes a foundation model built upon a two-branch architecture.
One branch processes seismic waveform data, which are first transformed into time-frequency representations using the Short-Time Fourier Transform (STFT).
The other branch encodes the corresponding event-related metadata associated with each waveform\footnote{This information branch incorporates eight types of attributes, including P arrival time, P weight, P travel time, S arrival time, S weight, source distance, back azimuth, and coda sample length.}.
The model is pretrained using a contrastive learning strategy, wherein the waveform branch and the information branch are jointly optimized to align representations of matching waveform-metadata pairs while distancing non-matching pairs. 
After pretraining, the learned representations are evaluated across multiple downstream tasks, including event classification, event localization, and focal mechanism analysis. 
Although SeisCLIP follows the foundation model paradigm and demonstrates the effectiveness of multimodal contrastive pretraining, it is primarily focused on seismic waveform events rather than seismic images, which are used in interpretation tasks such as facies, faults, or salt segmentation. 
Consequently, its scope and evaluation setting differ from works targeting image-based seismic interpretation, reinforcing the need for benchmarks specifically to seismic image foundation models.

Cai \etal~\cite{cai2026seismicxm} propose SeismicXM, a foundation model designed for single-station seismic waveform analysis. 
Its architecture comprises five main components: a waveform encoder, task-embedding layers, positional encoding, transformer blocks, and multi-task decoder heads.
Pretraining follows a multi-task learning strategy that jointly optimizes event classification, seismic phase picking, P-wave first-motion polarity determination, and waveform reconstruction.
The model is subsequently evaluated on phase picking, event classification, and polarity determination, achieving competitive performance relative to task-specific models while requiring adaptation of only the decoder heads.
Similar to SeisCLIP, SeismicXM operates on seismic waveforms rather than seismic images, limiting direct comparison with interpretation tasks such as facies, fault, or salt segmentation.

Overall, existing studies highlight the potential of foundation models for seismic applications, but heterogeneous evaluation protocols and limited reproducibility hinder direct comparison, as summarized in Table~\ref{tab:related_foundation_models}.
Consequently, it remains difficult to determine whether observed gains arise from representation quality, architecture, or evaluation choices.
A unified, reproducible, and task-aware benchmark is therefore needed to enable controlled comparisons across architectures, pretraining strategies, and adaptation protocols, supporting more systematic and transparent progress in the field.

\begin{table*}[!ht]
  \centering
  \small
  \caption{
    Summary of recent foundation-models for seismic applications, their evaluation characteristics and limitations. 
    \label{tab:related_foundation_models}
  }
  \renewcommand{\arraystretch}{1.2}
  \resizebox{\textwidth}{!}{
  \begin{tabular}{p{2.1cm} p{2.5cm} p{2.5cm} p{4.0cm} p{4.8cm}}
    \toprule
    \textbf{Work} &
    \textbf{Pretraining} &
    \textbf{Downstream Tasks} &
    \textbf{Main Findings} &
    \textbf{Main Limitations / Observations} \\
    \midrule

    SFM~\cite{sheng2025seismic}
    &
    MAE on large-scale unlabeled seismic images
    &
    Denoising, inversion, facies segmentation
    &
    Seismic-domain pretraining yields competitive performance across multiple tasks.
    &
    Baselines are trained from scratch, making it difficult to separate architectural and pretraining gains. Limited preprocessing details also hinder reproducibility.
    \\

    \addlinespace

    Guo \etal~\cite{guo2025cross}
    &
    Natural-image pretraining
    &
    Fault and salt segmentation, facies classification
    &
    Demonstrates effective cross-domain transfer from natural images to seismic tasks.
    &
    No equivalent comparison with alternative pretrained models. Selecting hyperparameters based on the test set may introduce evaluation bias.
    \\

    \addlinespace

    Sansal \etal~\cite{sansal2025scaling}
    &
    MAE on 63 seismic surveys
    &
    Binary salt segmentation
    &
    Shows strong cross-basin generalization and scalable seismic pretraining.
    &
    Evaluation is limited to one downstream task, while code, weights, and datasets are not publicly released.
    \\

    \addlinespace

    Bi \etal~\cite{bi2026adapting}
    &
    Natural-image pretraining
    &
    Facies segmentation, inversion, attribute regression
    &
    Shows effective parameter-efficient transfer of pretrained vision foundation models to seismic interpretation tasks.
    &
    The limited number of datasets and tasks considered may restrict the generalizability of the results.
    \\

    \addlinespace

    SeisCLIP~\cite{si2024seisclip}
    &
    Contrastive learning on waveforms and event metadata
    &
    Event classification, localization, focal mechanism analysis
    &
    Shows transferable representations from multimodal seismic-event pretraining.
    &
    Focuses on seismic waveforms rather than seismic images, limiting direct comparison with image-based interpretation methods.
    \\

    \addlinespace

    SeismicXM~\cite{cai2026seismicxm}
    &
    Multi-task pretraining on single-station seismic waveforms
    &
    Phase picking, event classification, polarity determination
    &
    Achieves competitive performance across multiple waveform-analysis tasks while adapting only task-specific decoder heads.
    &
    Focuses on seismic waveforms rather than seismic images, limiting direct comparison with image-based interpretation tasks such as facies, fault, and salt segmentation.
    \\

    \bottomrule
  \end{tabular}
  }
\end{table*}



\section{Data Preparation}
\label{sec:data-preparation}

Creating a benchmark for seismic foundation models requires careful curation and standardization of datasets spanning multiple interpretation tasks that reflect the diversity of challenges in seismic interpretation.
Therefore, dataset and task selection, as well as data preparation, partitioning, and evaluation procedures, play an important role in ensuring fairness, reproducibility, and comparability across models. 
Thus, the selection of datasets and tasks for the DeepRock benchmark is guided by the following criteria:

\begin{enumerate}
  \item \textbf{CR1:} We ensure representativeness of core active seismic interpretation problems, including the three main categories of tasks commonly addressed in the literature: regression, semantic segmentation, and binary segmentation. 
  This diversity enables the benchmark to evaluate models across a broad spectrum of challenges, reflecting realistic application scenarios and avoiding over-specialization to a single task.

  \item \textbf{CR2:} We prioritize publicly available datasets provided in raw or minimally processed form, enabling a fully standardized and transparent data preparation pipeline. Open access to raw data is essential for reproducibility, as it allows independent application of preprocessing, partitioning, and evaluation protocols. In contrast, datasets distributed in preprocessed form without detailed documentation may introduce hidden biases and inconsistencies. Therefore, we favor datasets released in their original format or accompanied by clear and comprehensive preprocessing descriptions.

  \item \textbf{CR3:} We adopt tasks and evaluation metrics that are commonly used in prior works. 
  Aligning with established metrics preserves interpretability with respect to existing studies, while enforcing a unified and controlled evaluation protocol. This balance between continuity and standardization strengthens the benchmark as a reliable reference for assessing seismic foundation models.
\end{enumerate}

We selected datasets based on a prior survey of the literature~\cite{ssl-alonso}, which identified several works addressing seismic interpretation tasks alongside a diverse set of datasets.
Table~\ref{tab:dataset-list} summarizes representative datasets commonly used in the field, together with their characteristics and the criteria they satisfy.
The ``Works'' column lists selected studies that employ each dataset for supervised seismic interpretation, excluding unsupervised and self-supervised approaches. 
The considered objectives span channel identification, facies segmentation, fault detection, horizon detection, hydrocarbon detection, interpolation, salt segmentation, and seismic attribute regression, encompassing binary segmentation, multi-class segmentation, and regression tasks.

From this analysis, we observe that many datasets satisfy CR1 and CR3, but not all satisfy CR2, as they are distributed in preprocessed form or without sufficient documentation. For instance, although hydrocarbon detection is a very important task in seismic interpretation, many datasets used in this context are not publicly available, limiting their suitability for standardized benchmarking.

\begin{table}[!tb]
  \centering
  \caption{
    List of some datasets commonly used in the literature for seismic interpretation tasks, along with their characteristics and the criteria they satisfy. 
    CR1, CR2, and CR3 refer to the criteria defined in the text for dataset selection. 
    The ``Works'' column lists representative studies that have utilized each dataset for supervised seismic interpretation tasks.
  }
  \label{tab:dataset-list}
  \begin{tabular}{@{}llllll@{}}
  \toprule
  \textbf{Objective} &
    \textbf{Dataset} &
    \textbf{CR1} &
    \textbf{CR2} &
    \textbf{CR3} &
    \textbf{Works} \\ \midrule
  Channel Identification &
    cigChannel~\cite{cigchannel} &
    \cmark &
    \cmark &
    \cmark &
    \cite{cigchannel,zhao2025seismic,zhang20253d,zhao2025channel,yan2026multispectral} \\ \midrule
  \multirow{4}{*}{Facies Segmentation} &
    AICrowd SEAM-AI &
    \cmark &
    \cmark &
    \cmark &
    \cite{tolstaya2022deep,gutierrez2025performance,boillot2021deep,miranda2024self,li2023conss} \\
                                        & F3                     & \cmark & \cmark & \cmark &  \cite{f3,abid2022seismic,alaudah2019facies,tolstaya2022deep,liu2020seismic,zhang2021automatic,li2025self} \\
                                        & cigFacies              & \cmark & \cmark & \cmark &  \cite{gao2025cigfacies} \\
                                        & Penobscot              & \cmark & \cmark & \cmark &  \cite{baroni2019penobscot,chikhaoui2024self,zhao2023few,alsalmi2024automated} \\ \midrule
  \multirow{2}{*}{Fault Segmentation}    & Thebe                  & \cmark & \cmark & \cmark &  \cite{an2021deep,an2023understanding,li2022automatic,lin2022automatic,tang2024fault3dnnet} \\
                                        & FaultSeg               & \cmark & \cmark & \cmark &  \cite{faultseg,ahmad2021machine,dou2021attention,wu2021fault,ma2021rotated} \\ \midrule
  \multirow{2}{*}{Horizon detection}   & Penobscot              & \cmark & \cmark & \xmark &  \\
                                        & F3                     & \cmark & \cmark & \cmark &  \cite{tschannen2020extracting,liu2024seismic}\\  \midrule
  \multirow{1}{*}{Hydrocarbon Detection} & Sichuan Basin          & \cmark & \xmark & \cmark &  \cite{xue2021hydrocarbon} \\ \midrule
  \multirow{2}{*}{Salt Segmentation}     & TGS                    & \cmark & \cmark & \cmark &  \cite{bochu2023salt,sheng2025seismic,guarido2018machine,babu2024enhancing,dasari2024enhanced} \\
                                        & SFM                    & \cmark & \xmark & \cmark &  \cite{sheng2023seismic} \\ \midrule
  Seismic Attribute Calculation          & F3                     & \cmark & \cmark & \cmark &  \cite{hecker2023computing} \\ \bottomrule
\end{tabular}
\end{table}

From Table~\ref{tab:dataset-list}, we select a subset of datasets that satisfy all three criteria for inclusion in the DeepRock benchmark. 
To ensure a balanced and practical benchmark design, we adopt the following selection principles: 
(i) whenever possible, we prioritize real (non-synthetic) datasets, as they better reflect real-world conditions; 
(ii) we try to select distinct datasets for different tasks to reduce bias induced by dataset-specific characteristics and to better evaluate generalization across geological settings; 
(iii) we favor inherently 2D datasets to simplify the benchmark and ensure broader accessibility, while reserving 3D data for future extensions; 
(iv) we prioritize datasets with permissive research licenses (\eg, Creative Commons), enabling redistribution and facilitating reproducibility; and
(v) we select only one dataset per task to maintain a manageable benchmark size and avoid over-representation of specific tasks. Domain adaptation and generalization across same-task datasets are important research directions, but they are beyond the scope of this initial benchmark version.

While using multiple datasets per task could further strengthen generalization assessment, it also introduces additional challenges. 
In particular, different datasets for the same task often adopt inconsistent label definitions, annotation protocols, and class granularity (\eg, varying numbers of facies classes, different geological categorizations, or different scales for regression tasks). 
These discrepancies make it difficult to directly combine datasets or compare results in a unified manner, as models would need to reconcile mismatched label spaces and potentially learn incompatible decision boundaries. 
Addressing these issues requires careful harmonization of labels and task formulations across datasets, which is a non-trivial effort. 
For this reason, although incorporating multiple datasets per task is an important direction, it is reserved for future extensions of the benchmark.

Finally, we prioritize datasets that have been widely used in prior work, enabling meaningful comparison with existing results and providing context for expected performance levels. 
The final set of selected datasets is summarized in Table~\ref{tab:data-prep-samples}, including their characteristics, preprocessing procedures, partitioning strategies, and evaluation metrics. 
Each task is described in detail in the following subsections.



\begin{table*}[!tb]
\centering
\small
\caption{
    Tasks and datasets summary, including preprocessing steps, partitioning strategies, and evaluation metrics for each task. 
    FP32 denotes 32-bit floating point data type. 
    For the several evaluation metrics listed, we highlight the primary metric used for each task in bold. 
}
\label{tab:data-prep-samples}

\setlength{\tabcolsep}{4pt}
\renewcommand{\arraystretch}{1.15}

\begin{tabular}{
>{\centering\arraybackslash}m{2.2cm}
>{\centering\arraybackslash}m{2.0cm}
>{\centering\arraybackslash}m{3.5cm}
>{\centering\arraybackslash}m{4.5cm}
>{\centering\arraybackslash}m{2.5cm}
}
\toprule
\textbf{Task} & \textbf{Dataset} & \textbf{Notes} & \textbf{Train Sample/Label} & \textbf{Evaluation Metrics} \\
\midrule

Channel Identification (\textbf{Binary Seg.}) &
cigChannel \cite{cigchannel} &
{\scriptsize
\begin{list}{\textbullet}{
  \setlength{\leftmargin}{0pt}
  \setlength{\itemsep}{1pt}
}
  \item \textbf{Split:} Random Stratified (based on structural deformation) with 70/10/20 ratio
  \item \textbf{Shape:} $256 \times 256$, fp32
  \item \textbf{Size:} 143360 train, 20480 val, 40960 test
\end{list}}
&
\includegraphics[width=0.20\textwidth]{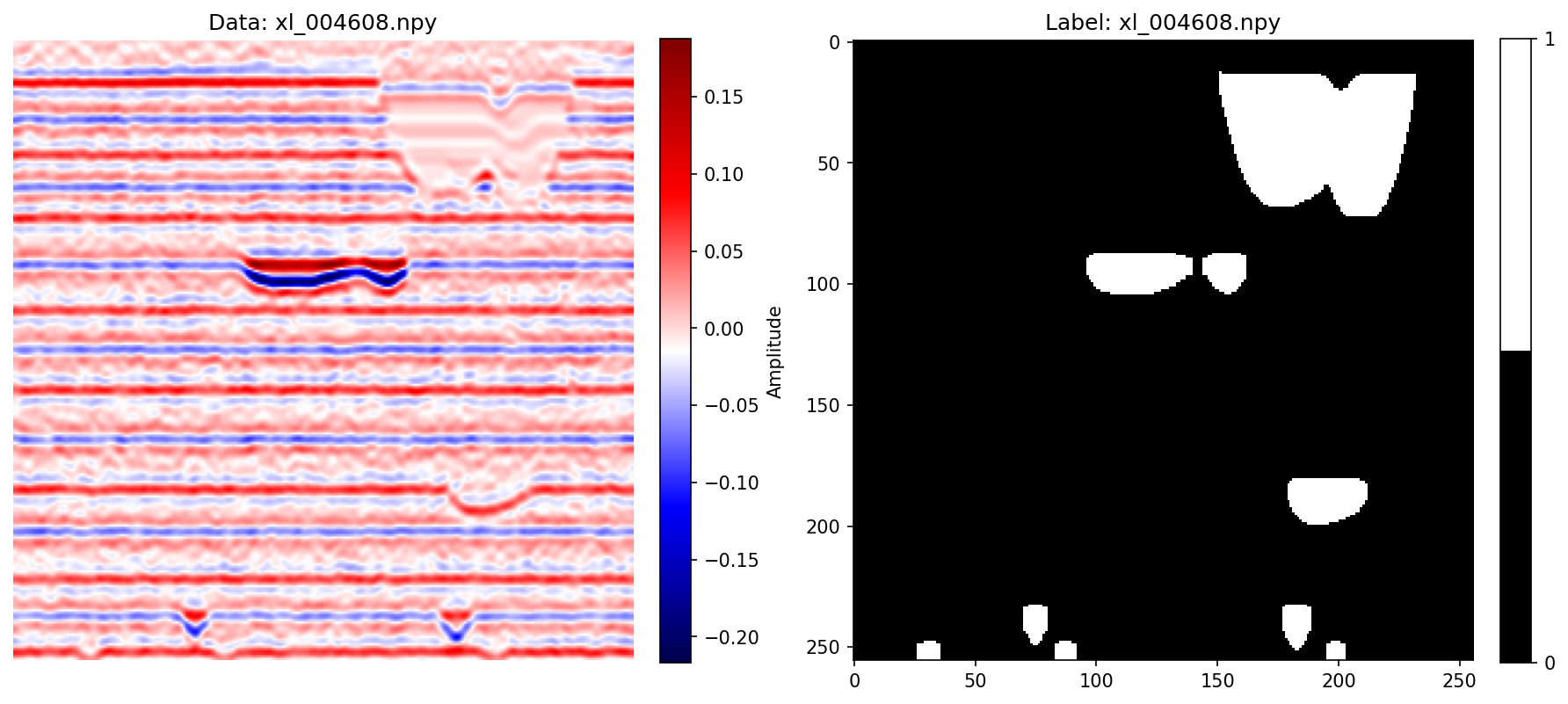}
&
{\scriptsize
\begin{list}{\textbullet}{
  \setlength{\leftmargin}{0pt}
  \setlength{\itemsep}{1pt}
}
  \item \textbf{Intersection Over Union (IoU)}
  \item Area Under Precision-Recall Curve (AUPRC)
\end{list}}
\\

Facies Seg. (\textbf{Multi-class Seg.}) &
AIcrowd SEAM-AI~\cite{seamai} &
{\scriptsize
\begin{list}{\textbullet}{
  \setlength{\leftmargin}{0pt}
  \setlength{\itemsep}{1pt}
}
  \item \textbf{Split:} Deterministic cross-line based
  \item \textbf{Shape:} $1006 \times 590$, fp32
  \item \textbf{Size:} 531 train, 51 val, 200 test
\end{list}}
&
\includegraphics[width=0.20\textwidth]{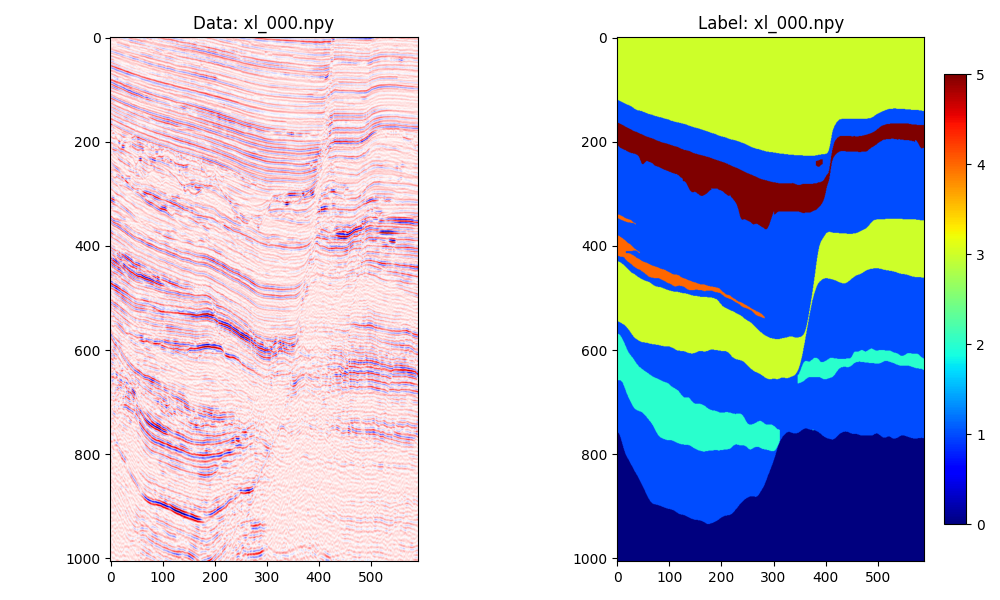}
&
{\scriptsize
\begin{list}{\textbullet}{
  \setlength{\leftmargin}{0pt}
  \setlength{\itemsep}{1pt}
}
  \item \textbf{Mean Intersection Over Union (mIoU)}
  \item Pixel Accuracy (PA)
\end{list}}
\\

Fault Seg. (\textbf{Binary Seg.}) &
Thebe~\cite{thebe2021dataset} &
{\scriptsize
\begin{list}{\textbullet}{
  \setlength{\leftmargin}{0pt}
  \setlength{\itemsep}{1pt}
}
  \item \textbf{Split:} Pre-defined splits
  \item \textbf{Shape:} Patches $96 \times 96$, fp32 (for train/val), and panel $500 \times 3174$, fp32 (for test)
  \item \textbf{Size:} 181029 patches for train, 64317 patches for val, 141 panels for test
\end{list}}
&
\includegraphics[width=0.20\textwidth]{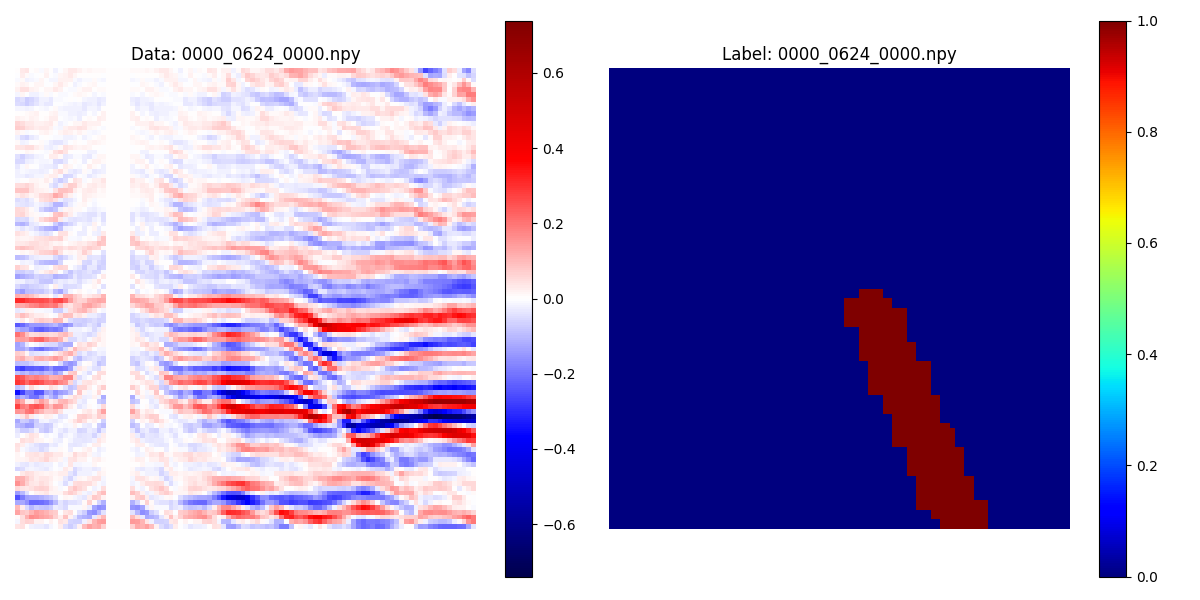}
&
{\scriptsize
\begin{list}{\textbullet}{
  \setlength{\leftmargin}{0pt}
  \setlength{\itemsep}{1pt}
}
  \item \textbf{BSDS Area Under Precision-Recall Curve (AUPRC)}
  \item Intersection Over Union (IoU) 
  \item BSDS Optimized Dataset Scale (ODS) \fscore 
  \item BSDS Optimized Image Scale (OIS) \fscore 
\end{list}}
\\

Salt Seg. (\textbf{Binary Seg.}) &
TGS~\cite{tgs2021salt} &
{\scriptsize
\begin{list}{\textbullet}{
  \setlength{\leftmargin}{0pt}
  \setlength{\itemsep}{1pt}
}
  \item \textbf{Split:} Random (70/10/20)
  \item \textbf{Resolution:} $101 \times 101$
  \item \textbf{Size:} 2800 train, 400 val, 800 test
\end{list}}
&
\includegraphics[width=0.20\textwidth]{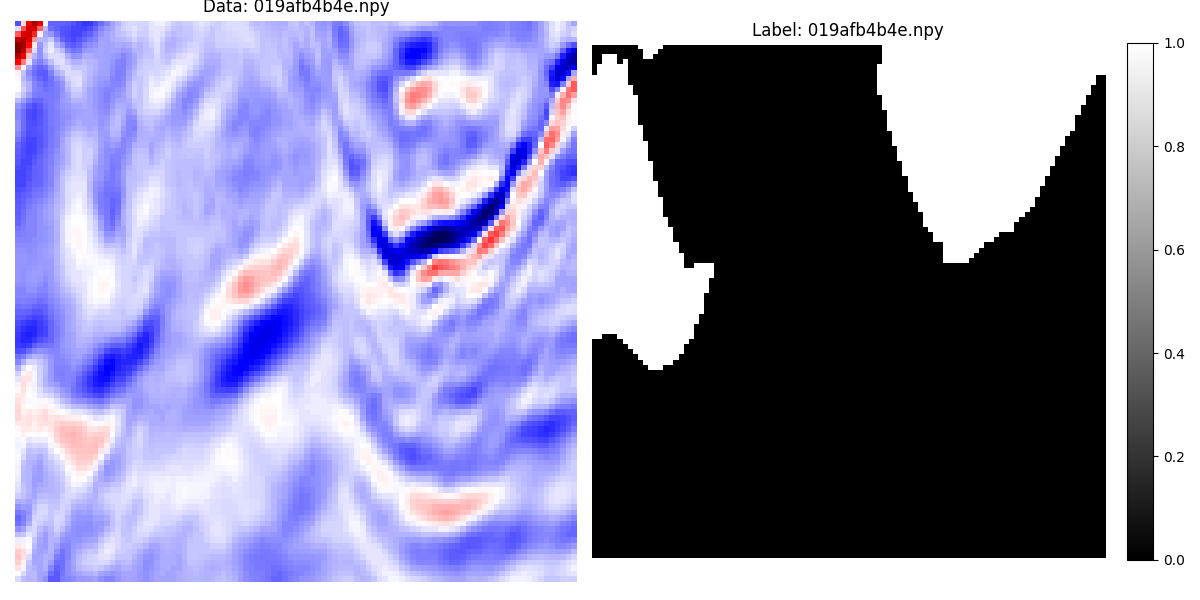}
&
{\scriptsize
\begin{list}{\textbullet}{
  \setlength{\leftmargin}{0pt}
  \setlength{\itemsep}{1pt}
}
  \item \textbf{Mean Intersection Over Union (mIoU)} under different thresholds
  \item Area Under Precision-Recall Curve (AUPRC)
\end{list}}
\\

Envelope Attribute Calculation  (\textbf{Regression})  &
F3~\cite{f3} &
{\scriptsize
\begin{list}{\textbullet}{
  \setlength{\leftmargin}{0pt}
  \setlength{\itemsep}{1pt}
}
  \item \textbf{Split:} Pre-defined splits
  \item \textbf{Shape:} $255 \times 701$, fp32
  \item \textbf{Size:} 351 train, 50 val, 200 test
\end{list}}
&
\includegraphics[width=0.20\textwidth]{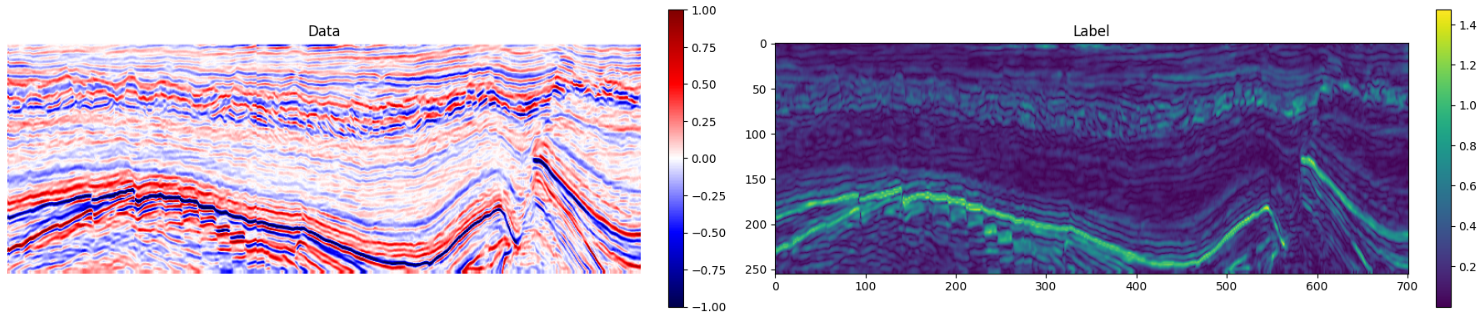}
&
{\scriptsize
\begin{list}{\textbullet}{
  \setlength{\leftmargin}{0pt}
  \setlength{\itemsep}{1pt}
}
  \item \textbf{Peak Signal-to-Noise Ratio (PSNR)}
  \item Structural Similarity Index Measure (SSIM)
  \item Multiscale Structural Similarity Index Measure (MS-SSIM)
\end{list}}
\\

Semblance Attribute Calculation  (\textbf{Regression})  &
F3~\cite{f3} &
{\scriptsize
\begin{list}{\textbullet}{
  \setlength{\leftmargin}{0pt}
  \setlength{\itemsep}{1pt}
}
  \item \textbf{Split:} Pre-defined splits
  \item \textbf{Shape:} $255 \times 701$, fp32
  \item \textbf{Size:} 351 train, 50 val, 200 test
\end{list}}
&
\includegraphics[width=0.20\textwidth]{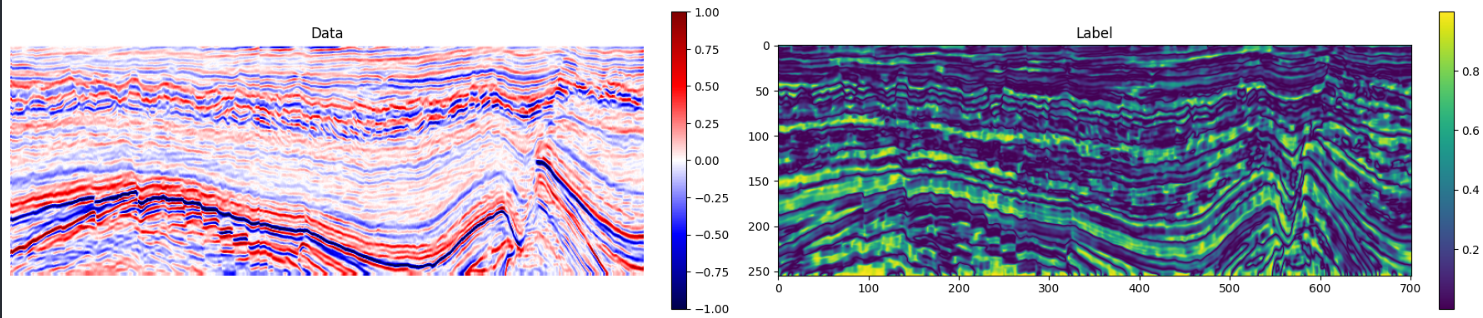}
&
{\scriptsize
\begin{list}{\textbullet}{
  \setlength{\leftmargin}{0pt}
  \setlength{\itemsep}{1pt}
}
  \item \textbf{Peak Signal-to-Noise Ratio (PSNR)}
  \item Structural Similarity Index Measure (SSIM)
  \item Multiscale Structural Similarity Index Measure (MS-SSIM)
\end{list}}
\\

\bottomrule
\end{tabular}

\end{table*}


\subsection{Channel Segmentation}

Paleochannels are buried fluvial systems preserved in the subsurface and are of considerable interest for applications such as hydrocarbon exploration, groundwater assessment, and paleoenvironmental reconstruction. 
In this task, we formulate paleochannel identification as a binary segmentation problem, where the objective is to delineate channel-related geological structures from seismic images. 
The complex morphology of these systems, often characterized by irregular geometries and varying scales and different deeper, combined with post-depositional geological processes (\eg, folding and faulting), makes manual interpretation both time-consuming and prone to subjectivity. 
These challenges motivate the use of deep learning-based segmentation methods, which can automatically capture subtle spatial patterns and improve consistency in large-scale seismic interpretation workflows.

For this task, we adopt the cigChannel dataset~\cite{cigchannel}, a large-scale synthetic benchmark specifically designed for seismic channel interpretation. The dataset comprises 3D seismic volumes of size $256 \times 256 \times 256$, generated through a geostatistical and geophysical forward modeling pipeline that produces geologically realistic structures along with precise, noise-free ground-truth annotations.

The full dataset contains 1600 volumes covering three main channel types: (i) meandering channels, (ii) tributary channel networks, and (iii) submarine canyons. In this work, we focus on the assorted channel subset, which consists of 400 volumes containing a mixture of all three channel types along with non-channel regions. This subset provides multi-class annotations, including non-channel areas, terrestrial channels (meandering and tributary systems), and submarine canyons\footnote{The remaining 1200 volumes are divided into three disjoint subsets of 400 volumes each, where each subset contains only a single channel type. We select the assorted subset to better evaluate the model's ability to generalize across diverse channel morphologies and geological settings within a unified scenario.}. We, however, reformulate the task as binary segmentation by merging all channel-related classes into a single positive class, while non-channel areas are treated as negative class.

To increase structural variability, the dataset incorporates different deformation regimes, resulting in four structural categories:
\begin{itemize}
    \item \textbf{Horizontal:} channels are embedded in undeformed, stratigraphically flat layers, representing low-complexity scenarios (50 volumes).
    \item \textbf{Inclined:} channels are tilted due to mild tectonic deformation, introducing geometric variability while largely preserving continuity (50 volumes).
    \item \textbf{Folded:} channels are affected by folding processes, producing curved and non-linear geometries that challenge spatial consistency (200 volumes).
    \item \textbf{Folded and faulted:} channels exhibit both folding and faulting, leading to discontinuities and highly complex structural patterns (100 volumes).
\end{itemize}

To ensure a balanced and representative evaluation, we adopt a stratified partitioning strategy based on these structural categories. Specifically, volumes are split into training (70\%), validation (10\%), and test (20\%) sets independently within each category (horizontal, inclined, folded, and folded and faulted). This strategy preserves the distribution of geological complexity across splits while preventing spatial and structural leakage. Overall, this results in 280 training volumes, 40 validation volumes, and 80 test volumes.

Although the dataset is inherently three-dimensional and prior works commonly operate on full volumes, we adopt a 2D processing protocol. Thus, each 3D volume is sliced along the inlines and crosslines axes to generate 2D seismic sections, from which patches of size $256 \times 256$ are extracted and treated as independent samples.
No additional preprocessing steps, such as filtering, normalization, or data augmentation, are applied. All extracted patches are stored as NumPy arrays following a unified directory structure, ensuring consistency, reproducibility, and seamless integration with the other tasks in the benchmark.

For this task, we adopt the Intersection over Union (IoU), also known as the Jaccard index, as the primary evaluation metric. IoU quantifies the agreement between the predicted segmentation and the ground-truth annotation by measuring the ratio of their intersection to their union. The IoU score ranges from 0 to 1, where higher values indicate better segmentation performance. It can be expressed in terms of the confusion matrix as shown in Equation~\ref{eq:iou}, where $\mathrm{TP}$, $\mathrm{FP}$, and $\mathrm{FN}$ denote the numbers of true positive, false positive, and false negative pixels, respectively.

\begin{equation}
\mathrm{IoU} =
\frac{\mathrm{TP}}
{\mathrm{TP}+\mathrm{FP}+\mathrm{FN}}
\label{eq:iou}
\end{equation}

Works such as Zhao \etal~\cite{zhao2025channel}, which also formulate this task as binary segmentation, report IoU scores of 86.7\%. 
However, these results are not directly comparable to those obtained in our benchmark for several reasons. 
First, their study employs 3D models, whereas our setting adopts a 2D processing protocol, which imposes different modeling constraints and input representations. 
Second, they rely on substantially smaller subsets of the dataset (\eg, 240~\cite{zhao2025channel} or even 150 volumes~\cite{zhao2025seismic}), often without stratified sampling across structural regimes. 
As a result, such evaluations may not fully capture the variability in geological complexity present in the data.

In contrast, our benchmark utilizes the full set of 400 volumes and enforces a stratified partitioning across deformation categories. 
By exposing models to a broader range of geological scenarios and enforcing controlled evaluation conditions, our protocol enables a more comprehensive assessment of representation transferability and robustness across synthetic geological settings, both of which are essential properties of seismic foundation models.

\subsection{Seismic Facies Segmentation}

This task focuses on multi-class semantic segmentation of seismic images, where each pixel is assigned a seismic facies label. 
Seismic facies segmentation requires modeling both fine-grained textural characteristics and large-scale stratigraphic context, as facies boundaries are often laterally continuous and extend over long spatial ranges within the seismic volume.

For this task, we selected the AIcrowd SEAM-AI dataset~\cite{seamai}, which comprises a three-dimensional seismic volume with the corresponding facies annotations. Although the dataset provides one training volume and two test volumes, only the training volume contains labels and is therefore used in this work. To enable supervised learning and evaluation for downstream tasks, the labeled volume is deterministically partitioned along the crossline direction into three contiguous subsets, following the same partitioning strategy adopted by Tolstaya and Egorov~\cite{tolstaya2022deep}. The first block of crosslines (200 crosslines) is assigned to the test set, followed by a validation block of 51 crosslines, while the remaining crosslines are used for training.

Two-dimensional slices are extracted from the three-dimensional volume and stored as NumPy arrays. The training set includes both inline and crossline slices, whereas the validation and test sets contain only crossline slices. 
No additional filtering, normalization, or data augmentation is applied during preprocessing.

For this task the mean Intersection over Union (mIoU) is widely adopted as the primary evaluation metric, as it is the standard metric for multi-class semantic segmentation. The mIoU is computed by averaging the IoU over all classes, thereby providing a balanced assessment of model performance across the different facies categories. Formally, it is defined as shown in Equation~\ref{eq:miou}, where $C$ is the number of classes, and $\mathrm{TP}_c$, $\mathrm{FP}_c$, and $\mathrm{FN}_c$ denote the numbers of true positive, false positive, and false negative pixels for class $c$, respectively.

\begin{equation}
\mathrm{mIoU} =
\frac{1}{C} \sum_{c=1}^{C}
\frac{\mathrm{TP}_c}
{\mathrm{TP}_c+\mathrm{FP}_c+\mathrm{FN}_c}
\label{eq:miou}
\end{equation}

Works such as Tolstaya and Egorov~\cite{tolstaya2022deep} report mIoU scores up to 77.0\% for this task, while Gutierrez \etal~\cite{gutierrez2025performance} report mIoU scores of 76.0\%. 
These results are directly comparable to those obtained in our benchmark, as they rely on the same dataset and follow a similar partitioning strategy. 
However, some approaches, such as Tolstaya and Egorov~\cite{tolstaya2022deep}, incorporate additional techniques, including data augmentation and pseudo-labeling, to enhance performance. 
While effective, these strategies introduce additional sources of variability that can obscure the individual contributions of the model architecture and training procedure.

In contrast, our benchmark deliberately excludes such enhancement techniques in order to maintain a controlled and standardized evaluation setting. 
This design choice allows us to assess the intrinsic generalization capabilities of pretrained models without confounding factors, providing a clearer and more interpretable measure of their performance on the core task of seismic facies segmentation. 

\subsection{Fault Segmentation}

This task addresses binary semantic segmentation of seismic data, with the objective of identifying fault structures within seismic images. 
Fault segmentation requires sensitivity to subtle reflector discontinuities and localized structural offsets, and is particularly challenging due to severe class imbalance and the often weak, sparse, and discontinuous seismic signatures of faults.

For this task, we select the Thebe dataset~\cite{thebe2021dataset}, a publicly available benchmark specifically designed for seismic fault detection. 
It comprises nine labeled seismic volumes for training, two for validation, and three for testing, following a predefined split, with each volume annotated using three-dimensional binary fault masks. 
We selected Thebe over alternatives such as FaultSeg~\cite{faultseg} due to its larger scale and non-synthetic nature. 
The annotations were produced by experts from the Fault Analysis Group at University College Dublin, focusing on faults with vertical displacements greater than 20 m within specific regions of interest and depth ranges (approximately 2 to 4 km). 
These characteristics make Thebe more representative of real-world conditions and provide a more reliable benchmark for evaluating model generalization.

We adopt a preprocessing pipeline similar to that of An \etal~\cite{an2021deep}, in which the 3D seismic volumes are sliced along the first spatial axis to generate two-dimensional sections. 
From each section, patches of size $96 \times 96$ pixels are extracted using a stride of 48 pixels in both spatial dimensions. 
To partially mitigate class imbalance, we retain only patches containing at least 3\% fault pixels, discarding those dominated by background. 
No additional preprocessing steps (\eg, filtering, normalization, or data augmentation) are applied. 
All extracted patches are stored as NumPy arrays within a standardized directory structure, ensuring consistency across the benchmark.

It is important to note that training and validation are performed on extracted patches, whereas evaluation is conducted at the level of full seismic panels. 
To this end, test volumes are first sliced into 2D sections, from which patches of the same size as those used during training are extracted using a sliding window approach. 
Predictions are then aggregated to reconstruct the full-resolution segmentation of each panel. 
In our benchmark, an overlap of 50\% is used during patch extraction at evaluation time, and aggregation is performed by averaging predicted probabilities at overlapping locations, followed by thresholding to obtain the final binary mask.


A second aspect concerns the evaluation region. Following the protocol adopted by An \etal~\cite{an2021deep}, we crop each test seismic section to rows 800--1300 before evaluation. 
This cropping restricts the analysis to the depth interval in which fault annotations are densely available, avoiding evaluation in unlabeled regions and ensuring consistency with the original benchmark protocol. 
The cropping is applied exclusively to the test set, whereas training and validation patches are extracted from the full-height seismic sections, as mentioned above.
Consequently, each test panel has dimensions of $500 \times 3174$ pixels, compared with the original $1537 \times 3174$ pixels.

After reconstructing the full-resolution prediction maps for each test panel, model performance is evaluated following the boundary-matching protocol of the Berkeley Segmentation Dataset and Benchmark (BSDS)~\cite{arbelaez2010contour}. 
This protocol is well suited to fault segmentation because faults form thin, boundary-like structures, for which strict pixelwise comparison can excessively penalize small spatial offsets. 
Instead, BSDS establishes one-to-one correspondences between predicted and ground-truth fault pixels within a predefined spatial tolerance. 
Matched predictions are counted as true positives, while unmatched predictions and ground-truth pixels are counted as false positives and false negatives.

The network predicts a probability map $\mathbf{P}\in[0,1]^{H\times W}$, which is converted into a binary fault map at threshold $\tau$ as

\begin{equation} 
  \hat{\mathbf{Y}}_{\tau}(i,j)= 
  \begin{cases} 
    1, & \mathbf{P}(i,j)\geq\tau,\\ 
    0, & \mathbf{P}(i,j)<\tau, 
  \end{cases} 
  \label{eq:threshold} 
\end{equation}

For each threshold, precision and recall are computed from the BSDS boundary correspondences,

\begin{equation}
\mathrm{Precision}(\tau)=
\frac{\mathrm{TP}}{\mathrm{TP}+\mathrm{FP}},
\qquad
\mathrm{Recall}(\tau)=
\frac{\mathrm{TP}}{\mathrm{TP}+\mathrm{FN}}.
\label{eq:pr}
\end{equation}

Given the strong imbalance between fault and non-fault pixels, performance is primarily assessed using the Area Under the Precision--Recall Curve (AUPRC), reported as Average Precision (AP). The precision--recall curve is obtained by varying $\tau$, with AP computed as

\begin{equation}
\mathrm{AP} = 
\sum_n (R_n-R_{n-1})P_n,
\label{eq:ap_discrete}
\end{equation}

where $P_n$ and $R_n$ are the boundary-matched precision and recall at the $n$-th threshold. AP summarizes performance across operating thresholds and is therefore less dependent on an arbitrary fixed threshold~\cite{najafzadeh2026improving}.

Following the BSDS evaluation protocol, we additionally compute Optimal Dataset Scale (ODS) and Optimal Image Scale (OIS). ODS corresponds to the maximum dataset-level \fscore obtained using a single threshold,

\begin{equation}
\mathrm{ODS} = \max_{\tau}F_1^{\mathrm{dataset}}(\tau),
\label{eq:ods}
\end{equation}

whereas OIS selects the optimal threshold independently for each test panel,

\begin{equation}
\mathrm{OIS} = 
\frac{1}{N}
\sum_{i=1}^{N}
\max_{\tau}F_1^{(i)}(\tau).
\label{eq:ois}
\end{equation}

where $N$ is the number of test images. 
Since both metrics determine the optimal threshold using the test set, they provide optimistic estimates of performance and should therefore be interpreted as upper bounds rather than realistic deployment metrics, while AP captures performance across the complete precision--recall curve and is adopted as the primary benchmark metric, so ODS and OIS are computed only as complementary measures to facilitate comparison with previous work.

For reference, An \etal~\cite{an2021deep} reported an AP of 75.7\% on this dataset using an U-Net architecture, 78.4\% using a Mobile DeepLabV3+, and 82.3\% using an specialized architecture named HED, which was later improved to 90.3\% by An \etal~\cite{an2023understanding}. 
For BSDS, the tolerance for boundary matching is set to 0.0075 and 100 thresholds are used to compute the precision--recall curve, the same values used in the original Thebe benchmark, allowing a direct comparison of our results with those reported in the literature. 



\subsection{Salt Body Segmentation}

This task consists of binary semantic segmentation of seismic images, where the objective is to classify each pixel either as a salt body or as the surrounding sediment. 
It is a dense prediction problem that requires learning spatially coherent representations capable of capturing strong impedance contrasts, sharp boundaries, and complex salt geometries, which are known to distort seismic wave propagation.

The TGS Salt Identification Challenge dataset~\cite{tgs2021salt} is a widely used benchmark for salt body segmentation, originally released as part of a Kaggle competition.
It consists of seismic images paired with binary masks that indicate the presence of salt bodies. The original dataset includes 4000 labeled training images and a separate set of unlabeled test images.
Images are provided in PNG format with a resolution of $101 \times 101$ pixels, with no consistent spatial reference or volumetric structure.

Since our benchmark focuses on supervised learning for downstream tasks, we utilize only the labeled portion of the dataset and construct our own training, validation, and test splits.
In the absence of metadata describing the relationship between images, we assume the samples can be treated as independent observations and do not originate from overlapping or spatially contiguous regions of the same seismic volume.
We adopt therefore a random dataset partitioning. 
Specifically, the set of 4000 labeled are randomly partitioned into training, validation, and test sets following an 70\%/10\%/20\% proportion, respectively.

No additional preprocessing is performed, and both images and masks are stored in NumPy format for efficient data loading. 

In regard to evaluation, The TGS Salt Identification Challenge introduced an evaluation metric that extends the conventional Intersection over Union (IoU) by assessing segmentation quality across multiple IoU thresholds defined thusly: let $\mathrm{IoU}$ denote the intersection-over-union metric between the predicted mask $\hat y$ and its respective ground-truth $y$ and let $T = \{0.50,0.55,\ldots,0.95\}$ be a set of thresholds.
For each threshold $t\in T$, a prediction is considered correct if $\mathrm{IoU}\geq t$.
Let $P(t)$ indicate whether the prediction satisfies the IoU threshold $t$

\begin{equation}
P(t)=
\begin{cases}
1, & \mathrm{IoU}\geq t,\\
0, & \mathrm{IoU}<t,
\end{cases}
\label{eq:tgs_precision}
\end{equation}

The sample's TGS score is computed as

\begin{equation}
\mathrm{TGS}(\hat y, y)
=
\frac{1}{10}
\sum_{t \in T}
P(t),
\label{eq:tgs}
\end{equation}

which corresponds to the fraction of IoU thresholds satisfied by the prediction.
The final TGS score is the average sample score across a dataset.
Compared with conventional IoU, the TGS score rewards segmentations that remain accurate under increasingly strict overlap requirements, making it less sensitive to isolated improvements at a single operating point and more discriminative with respect to boundary quality.

Unlike fault segmentation, where the severe foreground-background imbalance motivates the use of AP, salt and channel segmentation exhibit a substantially lower degree of class imbalance. Consequently, the TGS score provides a more suitable primary evaluation metric\footnote{It also turns the metric comparable to other works in literature that use the same dataset and evaluation protocol}, while AUPRC is reported as a complementary measure. For qualitative visualization, binary masks are generated using a threshold selected on the validation set by maximizing the \fscore and then applied unchanged to the test set.

Bochu \etal~\cite{bochu2023salt} report IoU scores of 87.5\% for this task, while Sheng \etal~\cite{sheng2025seismic} report 91.4\%. 
It is important to note that Sheng \etal~\cite{sheng2025seismic} adopt a different evaluation strategy, using a split of 3500 images for training and 500 for testing without a dedicated validation set, and reporting the best test IoU across training epochs. 
This practice may lead to overfitting to the test set and an overly optimistic estimate of generalization performance.
Therefore, while the results of Sheng \etal~\cite{sheng2025seismic} provide useful context, they are not directly comparable to those obtained in our benchmark and should be interpreted with caution. 

\subsection{Seismic Attribute Calculation}

We formulate seismic attribute calculation as a supervised regression task, where the objective is to predict 
real-valued seismic attributes directly from raw seismic amplitude data. This task requires models to capture fine-grained amplitude variations, local texture patterns, and directional structures inherent to seismic signals. Although many seismic attributes can be computed using deterministic signal-processing techniques, learning-based approaches offer an efficient alternative by approximating these mappings while significantly reducing computational cost at inference time, which is particularly advantageous for large-scale seismic surveys.

For this task, we use the Netherlands Offshore F3 Block dataset provided by Alaudah~\cite{f3}. This dataset consists of three three-dimensional seismic volumes with normalized amplitude values. The first volume, with dimensions $401 \times 255 \times 701$, is used for training and validation; the second volume, with dimensions $200 \times 255 \times 701$, is used for testing; and a third volume, with dimensions $601 \times 200 \times 255$, is discarded due to its inconsistent spatial configuration. Although the dataset also provides facies label volumes for segmentation tasks, these annotations are not used here, as our focus is on attribute regression.

We consider two widely used seismic attributes:
\begin{itemize}
    \item \textbf{Envelope:} represents the instantaneous amplitude of the seismic trace, highlighting reflector strength and continuity;
    \item \textbf{Semblance:} measures the coherence of seismic reflections across neighboring traces, providing information about structural consistency.
\end{itemize}
For each seismic volume, these attributes are computed using standard signal-processing methods, resulting in target volumes with the same spatial dimensions as the input seismic data.

To construct the training and validation sets, the training volume is split along the first spatial axis in a contiguous manner, with the first 351 slices (approximately 80\%) used for training and the remaining 50 slices (approximately 20\%) used for validation. This partitioning strategy preserves spatial continuity within each subset while avoiding overlap between them. The second volume is used exclusively for testing, ensuring a clear separation between training and evaluation data.

No additional preprocessing steps, such as filtering, normalization, or data augmentation, are applied. All samples are stored as NumPy arrays following a standardized directory structure, ensuring consistency, reproducibility, and seamless integration with the other tasks in the benchmark.

For this task, we adopt the Peak Signal-to-Noise Ratio (PSNR) as the primary evaluation metric, as it quantifies the similarity between the predicted and ground-truth attribute values. PSNR is derived from the Mean Squared Error (MSE) and measures reconstruction quality on a logarithmic scale, with higher values indicating greater similarity between the reconstructed and reference attribute maps. It is defined as

\begin{equation}
    \mathrm{PSNR}(\hat y, y) = 10\log_{10} \left( \frac{L^2}{\mathrm{MSE}} \right),
    \label{eq:psnr}
\end{equation}

where $L$ is the dynamic range of the attribute values, and
\begin{equation}
    \mathrm{MSE} = \frac{1}{HW} {\bigl\lVert \hat y - y \bigr\rVert}^2,
    \label{eq:mse}
\end{equation}

with $\hat y, y \in \mathbb{R}^{H\times W}$ denoting the predicted and ground-truth attribute maps respectively and $\left\lVert \cdot \right\rVert$ being the Frobenius norm.

As complementary metrics, we also report the Structural Similarity Index Measure (SSIM), which assess structural fidelity rather than pixel-wise agreement. SSIM compares local luminance, contrast, and structural information between two images and is defined as

\begin{equation}
    \mathrm{SSIM}(x,y) =
        \frac{(2\mu_x\mu_y+C_1)(2\sigma_{xy}+C_2)}
             {(\mu_x^2+\mu_y^2+C_1)(\sigma_x^2+\sigma_y^2+C_2)},
    \label{eq:ssim}
\end{equation}

where $\mu_x$ and $\mu_y$ are the local means, $\sigma_x^2$ and $\sigma_y^2$ are the local variances, $\sigma_{xy}$ is the covariance between the predicted and ground-truth images, and $C_1$ and $C_2$ are small constants introduced for numerical stability.




While PSNR measures reconstruction fidelity in terms of pixel-wise error, SSIM evaluate the preservation of structural information, making them particularly suitable for seismic attribute prediction, where maintaining geological continuity and texture is often more important than minimizing absolute intensity differences.

For the envelope and semblance regression tasks, Hecker \etal~\cite{hecker2023computing} report Peak Signal-to-Noise Ratio (PSNR) scores of 39.35 dB and 23.15 dB, respectively, using an U-Net architecture.
These results are broadly comparable to those obtained in our benchmark, as they rely on the same dataset and a similar evaluation setup. 
However, their approach does not include a dedicated validation set and reports performance from the final training epoch, which may not correspond to the best generalizing model.
In contrast, our benchmark enforces a validation-based model selection strategy, where checkpoints are chosen based on validation performance. 
This protocol provides a more reliable estimate of generalization and reduces the risk of overfitting, leading to a more robust and interpretable evaluation of model performance.

\section{Evaluation of Seismic Foundation Models}
\label{sec:evaluation}

This section describes the standardized evaluation protocols provided by DeepRock to ensure fair, transparent, and reproducible comparison across seismic foundation models. The primary objective is to decouple the contributions of architectural design, pretraining strategy, and adaptation mechanism from confounding experimental factors such as inconsistent data splits, checkpoint selection criteria, optimization schedules, or supervision budgets. By enforcing unified evaluation protocols, the benchmark enables controlled assessment of representation transferability across downstream tasks and supervision regimes.

Although this work does not propose new foundation models, we provide representative evaluations to demonstrate the discriminative power and practical utility of the benchmark for comparing pretrained representations under realistic seismic interpretation scenarios.

\begin{figure}[!ht]
  \centering
  \includegraphics[width=\textwidth]{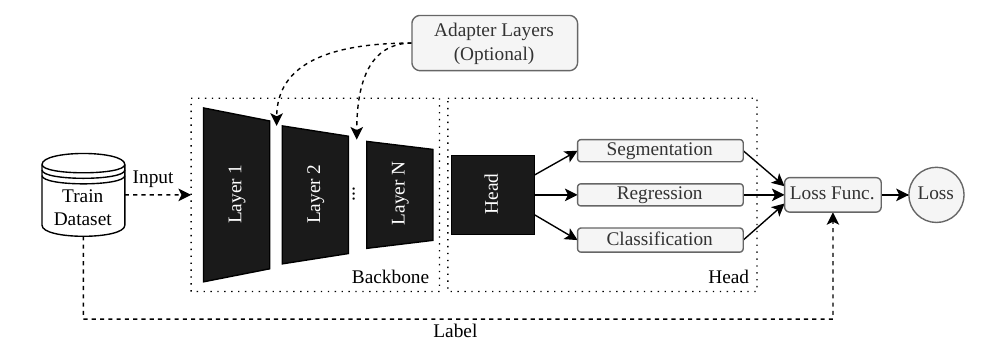}
  \caption{Overview of the evaluation workflow for seismic foundation models. The benchmark provides standardized protocols for training and evaluating models across multiple downstream tasks, adaptation scenarios, and supervision regimes.}
  \label{fig:workflow}
\end{figure}

Figure~\ref{fig:workflow} summarizes the downstream evaluation pipeline adopted throughout the benchmark. A model is viewed as three conceptually independent components:

\begin{itemize}
    \item a \textbf{backbone}, responsible for extracting high-level representations from the seismic input;
    \item a task-specific \textbf{head}, which maps these representations to the desired output (segmentation masks, regression maps, class probabilities, etc.);
    \item optional \textbf{adapter layers} (\eg, LoRA), inserted within the backbone to enable parameter-efficient adaptation.
\end{itemize}

Depending on the adaptation protocol, the backbone may remain frozen, be partially optimized through adapter layers, or be fully fine-tuned. 
In contrast, the task-specific head is always optimized. 
The head itself may range from a simple linear layer to a more sophisticated architecture depending on the downstream task. 
Finally, the amount of labeled training data may also vary, allowing the benchmark to evaluate both transferability and data efficiency.

These dimensions define the \textbf{DeepRock adaptation protocols}, which systematically investigate how pretrained representations transfer across different downstream tasks, adaptation strategies, and supervision regimes.

\subsection{Adaptation Protocols}
\label{section:adaptation-protocols}

A desirable foundation model should learn representations that generalize across downstream tasks while requiring as little task-specific adaptation as possible. To evaluate this property, we define three complementary adaptation protocols that isolate different aspects of representation quality and transferability.

\subsubsection*{Full Fine-Tuning Protocol (FT)}

The Full Fine-Tuning (FT) protocol represents the standard transfer-learning scenario. In this setting, the task-specific head is always optimized, while the backbone may either be fully fine-tuned or partially adapted through parameter-efficient modules such as LoRA.

When the backbone is fully optimized, the protocol evaluates the model's capacity to adapt its internal representations to the downstream task. When adapter layers are employed, only the adapters and the head are optimized while the original backbone weights remain frozen. Although parameter-efficient, this setting still performs end-to-end task adaptation and is therefore considered a variant of the FT protocol.

The task head may also vary depending on the evaluation objective. A simple linear head primarily assesses the quality of the pretrained representations, whereas a more expressive head additionally measures the interaction between the pretrained features and task-specific learning capacity.

Since the objective of this protocol is to maximize downstream performance through adaptation, the complete labeled training set is used during optimization.

For reproducibility, the following information should be reported when evaluating a model under the FT protocol:

\begin{itemize}
    \item backbone architecture and pretraining dataset and strategy (if any);
    \item head architecture;
    \item whether the backbone is fully fine-tuned or adapted using parameter-efficient modules;
    \item optimization details, including loss function, optimizer, learning-rate schedule, and other relevant hyperparameters;
    \item checkpoint-selection criterion.
\end{itemize}

\subsubsection*{Head-Only Adaptation Protocol (HO)}

The Head-Only (HO) protocol measures representation quality in pretrained backbones by attaching a low-capacity task head and fine-tuning only its parameters. 
This forces the model to solve the target task using strictly its existing pretrained features.

Under this protocol, the backbone acts solely as a fixed feature extractor, preventing any modification of the learned representations. 
Consequently, downstream performance directly reflects how informative and transferable the pretrained features are. 
When the task head consists of a single linear layer, this evaluation corresponds to the widely adopted \emph{linear probing} (or \emph{linear readout}) protocol commonly used in self-supervised learning research.

This protocol is particularly relevant when computational resources are limited, rapid deployment is required, or the objective is to compare representation quality independently of backbone adaptation. As in the FT protocol, the entire labeled training set is used during optimization.

The reported configuration should include:

\begin{itemize}
    \item backbone architecture, pretraining strategy, and the pretrained dataset used;
    \item head architecture;
    \item optimization details, including loss function, optimizer, learning-rate schedule, and other hyperparameters;
    \item checkpoint-selection criterion.
\end{itemize}

\subsubsection*{Limited Supervision Protocol (LS)}

The Limited Supervision (LS) protocol evaluates the data efficiency of pretrained representations by restricting the amount of labeled training data available during adaptation. This protocol reflects realistic seismic interpretation scenarios, where obtaining high-quality annotations is often expensive and time-consuming.

Conceptually, LS is a constrained version of the FT protocol: the adaptation procedure remains identical, but only a subset of the labeled training data is available. Consequently, the backbone may be either fully fine-tuned or adapted through parameter-efficient modules, while the task-specific head is always optimized.

Although LS can be viewed as a particular case of FT, we treat it as a separate evaluation protocol because it introduces additional methodological choices that can substantially influence performance, including the supervision budget, the sample-selection strategy, and the optimization budget. Explicitly reporting these factors is essential to ensure fair comparison and reproducibility across studies.

In fact, designing a standardized limited supervision protocol is challenging because seismic datasets and downstream tasks differ substantially in size, class distribution, acquisition geometry, and spatial organization. Rather than prescribing a single few-shot setting, we recommend evaluating performance across multiple supervision budgets. These budgets may be specified either as percentages of the training set or as fixed numbers of labeled samples per class, enabling meaningful comparisons across datasets with different scales and characteristics.

To ensure fair evaluation, all models should be trained using the same optimization budget for each supervision level. Since the number of training samples varies considerably across supervision budgets, DeepRock specifies the optimization budget in terms of the number of optimizer steps rather than the number of epochs. This avoids situations in which identical epoch counts correspond to substantially different amounts of optimization steps.

The benchmark also evaluates two complementary sample-selection strategies:

\begin{itemize}
    \item \textbf{Random Sampling}, where labeled samples are selected uniformly at random;
    \item \textbf{Equidistant Sampling}, which approximately distributes labeled samples throughout the dataset using a binary-tree partitioning strategy similar to that proposed by Marques \emph{et al.}~\cite{marques2025applying}.
\end{itemize}

Together, these strategies allow the benchmark to assess not only the data efficiency of pretrained representations but also the impact of different annotation strategies on downstream performance.

For reproducibility, the following information should be reported:

\begin{itemize}
    \item backbone architecture, pretraining strategy, and pretraining dataset;
    \item head architecture;
    \item whether the backbone is fully fine-tuned or adapted using parameter-efficient modules;
    \item optimization details, including the loss function, optimizer, learning-rate schedule, and other relevant hyperparameters;
    \item supervision budget (percentage of the training set or fixed number of labeled samples per class);
    \item sample-selection strategy;
    \item number of optimizer steps used during training;
    \item checkpoint-selection criterion.
\end{itemize}

\subsection{Research Questions Enabled by the Benchmark}
\label{sec:possible-questions}

By combining standardized adaptation protocols with controlled training procedures, DeepRock enables systematic investigation of fundamental questions in seismic foundation model development. Because all models are evaluated using identical data splits, preprocessing pipelines, optimization procedures, and model-selection criteria, observed performance differences can be more reliably attributed to architectural design, pretraining strategy, and adaptation protocol rather than experimental inconsistencies.

In particular, the benchmark enables investigation of the following research questions:

\begin{itemize}
    \item \textbf{Representation quality versus adaptability.} Do pretrained representations already capture information that is sufficiently aligned with seismic interpretation tasks, or does full model adaptation provide substantial additional gains? Comparing the HO and FT protocols quantifies the extent to which downstream performance depends on adapting the backbone rather than solely learning a task-specific head.

    \item \textbf{Architectural transferability.} Which architectural families (\eg, convolutional neural networks or vision transformers) learn representations that generalize most effectively across diverse seismic tasks? Evaluating multiple backbone families under identical protocols isolates the contribution of architectural design to downstream performance.

    \item \textbf{Impact of pretraining.} To what extent does domain-specific pretraining on seismic data improve transferability compared with pretraining on large-scale natural-image datasets? Direct comparison under identical evaluation protocols quantifies the benefits of domain alignment for learning transferable seismic representations.
    
    \item \textbf{Task affinity.} Do pretrained representations transfer equally well across different seismic interpretation tasks, or are they inherently better suited to certain problem families? Evaluating identical models across binary segmentation, multiclass segmentation, regression, and related tasks enables systematic analysis of task affinity and reveals which pretraining strategies produce more general-purpose representations.

    \item \textbf{Data efficiency.} How effectively do pretrained representations transfer under limited supervision? Evaluating models across multiple supervision budgets identifies architectures and pretraining strategies that achieve strong performance with few labeled samples, an important property for seismic applications where annotations are expensive and often scarce.
\end{itemize}

Models that consistently perform well across the HO, FT, and LS protocols demonstrate both high-quality pretrained representations and strong adaptability, making them promising candidates for a broad range of seismic interpretation applications.

More broadly, the benchmark provides a unified and reproducible framework for comparing seismic foundation models across architectures, pretraining strategies, adaptation protocols, downstream tasks, and supervision regimes. Such standardized evaluation is essential for enabling transparent, systematic, and reproducible progress in seismic foundation model development.

\subsection{Training Procedure}
\label{section:training-procedure}

To ensure fair comparison, all models should be trained under a unified evaluation protocol. For each downstream task, identical data splits, preprocessing pipelines, and evaluation metrics should be adopted, as described in the previous sections. Model selection should rely exclusively on validation performance, while the test set must remain completely unseen during both training and model selection.

Optimization should employ task-appropriate loss functions while maintaining consistent optimization procedures across the evaluated models whenever possible. Hyperparameters such as learning rate, optimizer, batch size, weight decay, data augmentation, and optimization budget should either be fixed or tuned within the same predefined search space. Any architecture-specific adjustments required for stable training should be explicitly documented and applied consistently to all models of the same family.

The specific training configurations adopted for the technical validation presented in this work are described in Section~\ref{sec:training-details}.

\section{Technical Validation}
\label{sec:technical-validation}

The objective of the technical validation is not to establish new state-of-the-art results, but to demonstrate how DeepRock can be used to systematically compare models under the standardized evaluation protocols introduced in Section~\ref{sec:evaluation}. 
To this end, we evaluate two representative models spanning two major architectural families: convolutional neural networks (CNNs) and vision transformers (ViTs), and initialized using different pretraining strategies. 
All experiments follow the same adaptation protocols, data splits, preprocessing pipeline, optimization procedure (except for the learning rate hyperparameter),
and model-selection criteria, ensuring that observed performance differences primarily reflect architectural design and pretraining strategy. 

\subsection{Models}

We evaluate two representative architectures: DeepLabV3 and Seismic Foundation Model (SFM)~\cite{sheng2025seismic}. Together, these models represent the two dominant architectural paradigms currently adopted in computer vision and seismic interpretation.

To investigate the influence of head (decoder) complexity, we evaluate a task-specific decoder (ASPP for DeepLabV3 and PUP for SFM) and a lightweight linear prediction head consisting of a single $1\times1$ convolution. 
The linear head isolates the quality of the pretrained representations, whereas the task-specific decoders additionally evaluate the interaction between the backbone features and a more expressive prediction head.
For the regression tasks, as their continuous nature may be hindered by the upsampling performed at the end of the previously listed decoders, we employ a larger linear head, and the task-specific decoders are replaced with an MLP with no upsampling after the fully-connected layer.

The main characteristics of the evaluated models are summarized in Table~\ref{tab:models}. 



\begin{table*}[!ht]
  \centering
  \small
  \caption{
    Models evaluated in the technical validation. 
    The ``Backbone Initialization'' column indicates the pretraining source used to initialize the backbone weights.
    The suffixes ``R'' and ``S'' in the ``Head'' column indicate the task type as regression and segmentation. 
    All prediction heads are randomly initialized.
    \label{tab:models}
  }
  \renewcommand{\arraystretch}{1.2}
  \begin{tabular}{ccccccc}
    \toprule
    \textbf{Model} &
    \textbf{Backbone} &
    \textbf{Family} &
    \textbf{Backbone Initialization} &
    \textbf{Head} &
    \textbf{Protocols} \\
    \midrule

    DeepLabV3    & ResNet-50 & CNN & MS-COCO supervised pretraining & ASPP$_{S}$/MLP$_{R}$ & FT, HO, LS \\
    DeepLabV3-Lin & ResNet-50 & CNN & MS-COCO supervised pretraining & Linear ($1\times1$ conv.)$_{R,S}$ & HO \\
    SFM       & ViT-B/16 & Transformer & SFM (seismic MAE pretraining) & PUP$_{S}$/MLP$_{R}$ & FT, HO, LS \\
    SFM-Lin   & ViT-B/16 & Transformer & SFM (seismic MAE pretraining) & Linear ($1\times1$ conv.)$_{R,S}$ & HO \\

    \bottomrule
  \end{tabular}
\end{table*}

\subsubsection*{DeepLabV3}

DeepLabV3 is a convolutional neural network designed for dense prediction. It combines a ResNet-50 backbone with Atrous Spatial Pyramid Pooling (ASPP), enabling multi-scale contextual aggregation through dilated convolutions. This architecture effectively captures both fine structural details and broader geological context, making it well suited for seismic interpretation tasks.

When pretrained initialization is used, the ResNet-50 backbone is initialized with weights trained on MS-COCO.

\subsubsection*{SFM}

Vision Transformers (ViTs) model long-range spatial dependencies through self-attention and have become one of the dominant architectures for visual representation learning. 
We adopt the implementation from the Seismic Foundation Model (SFM) framework~\cite{sheng2025seismic}, which employs a ViT-B/16 backbone. 
When pretrained initialization is used, the backbone is initialized with publicly available weights obtained through Masked Autoencoder (MAE) pretraining on a large-scale seismic dataset.

Since the original implementation expects fixed-resolution $224\times224$ inputs, we modify the model to support arbitrary image sizes by interpolating the learned positional embeddings to the spatial resolution of the input image.
This adaptation allows direct comparison with DeepLabV3 while preserving the original seismic resolution and avoiding unnecessary resizing or cropping.

\subsection{Training, Evaluation, and Implementation Details}
\label{sec:training-details}

All experiments follow the standardized evaluation protocol described in Section~\ref{sec:evaluation}. For every downstream task, identical data splits, preprocessing pipelines, evaluation metrics, and checkpoint-selection criteria are adopted. Model selection relies exclusively on validation performance, and the checkpoint achieving the best validation metric is used for final evaluation on the test set.

The common training configuration adopted throughout the technical validation is summarized in Table~\ref{tab:training}. 
Unless otherwise stated, all models share the same optimizer, optimization budget, and model-selection procedure. 
Task-specific loss functions are selected according to the prediction objective: cross-entropy for multiclass segmentation, a weighted combination of Dice and binary cross-entropy losses for binary segmentation following Bochu \etal~\cite{bochu2023salt}, and mean squared error (MSE) for regression. 

For the LS protocol, we evaluate multiple supervision budgets ranging from extremely low-resource settings (exactly 2 and 10 labeled samples) to progressively larger fractions of the training set (1\%, 5\%, 10\%, 50\%, and 100\%). 
Rather than fixing the number of epochs, we fix the optimization budget across supervision levels. Specifically, each model is trained for 10\% of the total optimization steps of the fully supervised baseline (100\% training data, 100 epochs), ensuring the same number of optimization steps regardless of the supervision budget.

\begin{table*}[!ht]
\centering
\caption{Training configuration adopted in the technical validation.}
\label{tab:training}
\renewcommand{\arraystretch}{1.15}
\begin{tabular}{p{3.8cm}p{11cm}}
\toprule
\textbf{Category} & \textbf{Configuration} \\
\midrule

\multicolumn{2}{l}{\textit{Optimization}}\\
\midrule

Optimizer &
Adam \\

Learning rate &
$10^{-4}$ for SFM and $10^{-3}$ for DeepLabV3 \\

Training budget &
100 epochs (FT and HO) \\

Checkpoint selection &
Best validation metric \\

Normalization &
Per-instance $z$-score \\

Data augmentation &
None \\

Random seeds &
3 independent runs \\

\midrule
\multicolumn{2}{l}{\textit{Task-specific loss functions}}\\
\midrule

Multiclass segmentation &
Cross-entropy \\

Binary segmentation &
$0.5L_{\mathrm{Dice}} + 0.5L_{\mathrm{BCE}}$ \\

Regression &
Mean Squared Error (MSE) \\

\midrule
\multicolumn{2}{l}{\textit{Limited Supervision (LS) protocol}}\\
\midrule

Supervision budgets &
2 samples, 10 samples, 1\%, 5\%, 10\%, 50\%, and 100\% of the training set \\

Sampling strategies &
Random and Equidistant \\

Optimization budget &
10\% of the total optimization steps in FT/HO (same for all supervision budgets) \\

\bottomrule
\end{tabular}
\end{table*}

All training and evaluation scripts, together with detailed instructions for reproducing every experiment, are publicly released as part of the DeepRock repository to promote transparency and facilitate reproducible research.

\subsection{Overall Analysis}


The technical validation demonstrates how DeepRock enables systematic comparison of foundation models under standardized adaptation protocols. Rather than aiming to establish new state-of-the-art performance, these experiments illustrate how the benchmark can be used to analyze the interplay between architecture, adaptation strategy, and task characteristics while controlling for differences in training procedures.

The results also provide preliminary evidence toward several of the research questions introduced in Section~\ref{sec:possible-questions}, particularly those concerning representation quality, architectural transferability, and task affinity.

\subsubsection*{FT Protocol}

\begin{figure}
  \centering
  \includegraphics[width=0.75\textwidth]{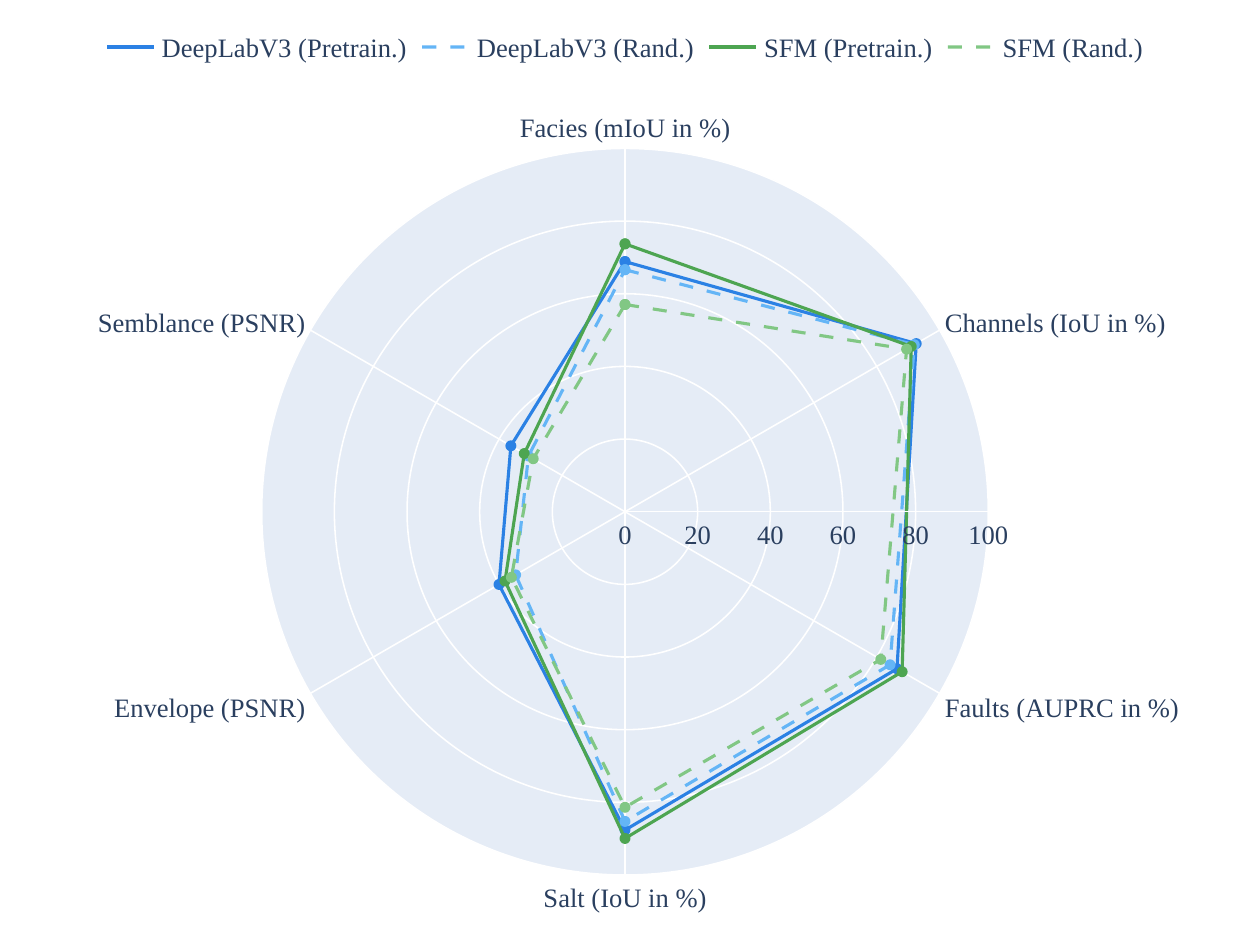}
  \caption{
    Radar plot summarizing the performance of each model on the benchmark tasks under the FT protocol. 
    The plot compares pretrained and randomly initialized models, highlighting the impact of pretraining on downstream performance. 
    \label{fig:radar-ft-results}
  }
\end{figure}

The FT protocol evaluates the maximum adaptation capability of each model by allowing all model parameters to be optimized for the downstream task. 
Two initialization strategies are considered: pretrained weights and random initialization. 
The numerical results are summarized in Table~\ref{tab:ft-results}, while Figure~\ref{fig:radar-ft-results} provides a complementary overview of the relative performance profiles across tasks. 

\begin{table*}[!ht]
  \centering
  \resizebox{\textwidth}{!}{
  \begin{threeparttable}
  \caption{
    Performance achieved by each model on the benchmark tasks under the FT protocol, with backbone initialized from pretrained weights (``Pretr.'' suffix) or randomly (``Rand.'' suffix). 
    Results are reported as mean $\pm$ standard deviation across three independent runs. 
    Both models use specialized task-specific heads. 
    The ``Reference'' column reports the best performance found in prior works using the same evaluation metric, trained in a full-fine-tuning protocol. 
    These values are obtained from works on Section~\ref{sec:data-preparation}. 
    Bold values indicates the best value in the row, excluding the ``Reference'' column.}
    \EB{Otávio, notei que muitos valores  nesta tabela foram ajustados. Houve alguma mudança nos experimentos? Isso mudou as conclusões?}
    \label{tab:ft-results}
  \renewcommand{\arraystretch}{1.25}
  \begin{tabular}{llllll}
    \toprule
    \textbf{Task (metric)} & \textbf{DeepLabV3 (Pretr.)} & \textbf{DeepLabV3 (Rand.)} & \textbf{SFM (Pretr.)} & \textbf{SFM (Rand.)} & \textbf{Reference} \\
    \midrule
    Facies (mIoU in \%) & 68.85 $\pm$ 3.29 & 66.62 $\pm$ 1.39 & \textbf{73.74 $\pm$ 1.72} & 57.04 $\pm$ 1.66 & 77.00 \\
    Channels (IoU in \%) & \textbf{92.57 $\pm$ 0.06} & 91.96 $\pm$ 0.14 & 90.99 $\pm$ 0.15 & 89.51 $\pm$ 0.17 & 86.70~\tnote{a} \\
    Faults (AUPRC in \%) & 86.45 $\pm$ 0.50 & 84.26 $\pm$ 0.39 & \textbf{88.09 $\pm$ 0.17} & 81.30 $\pm$ 0.91 & 90.30 \\
    Salt (IoU in \%) & 87.63 $\pm$ 0.22 & 85.25 $\pm$ 1.47 & \textbf{89.94 $\pm$ 0.57} & 81.37 $\pm$ 1.62 & 91.40 \\
    Envelope (PSNR) & \textbf{40.05 $\pm$ 0.09} & 34.76 $\pm$ 0.02 & 38.14 $\pm$ 0.04 & 36.11 $\pm$ 0.34 & 39.95 \\
    Semblance (PSNR) & \textbf{36.28 $\pm$ 0.18} & 30.69 $\pm$ 0.29 & 32.02 $\pm$ 0.08 & 29.17 $\pm$ 0.05 & 23.15 \\
    \bottomrule
  \end{tabular}

  \begin{tablenotes}[flushleft]
    \footnotesize
    \item[a] The reference was obtained using 3D models and a reduced subset of the dataset. Therefore, it is included only as contextual prior work and is not directly comparable to the benchmark results.
  \end{tablenotes}
  \end{threeparttable}
  }
\end{table*}

First, pretrained initialization consistently improves downstream performance compared to random initialization across both architectural families. 
This trend is evident in Figure~\ref{fig:radar-ft-results}, where the curves corresponding to pretrained models generally extend beyond those of their randomly initialized counterparts. 
The quantitative results in Table~\ref{tab:ft-results} further corroborate this observation, showing that pretraining leads to superior downstream performance across all evaluated settings. 
Together, these findings demonstrate that self-supervised pretraining provides a more effective initialization for fine-tuning, directly addressing the research question regarding the value of pretrained representations for downstream adaptation.

The magnitude of the pretraining gain, however, depends on both the downstream task and the model architecture. 
For channel segmentation, pretrained and randomly initialized models achieve relatively similar performance, suggesting that full end-to-end optimization can recover competitive solutions even without pretrained representations. 
In contrast, SFM exhibits substantially larger gains from pretraining on geological segmentation tasks, improving facies mIoU from $57.04\%$ to $73.74\%$, fault AUPRC from $81.30\%$ to $88.09\%$, and salt IoU from $81.37\%$ to $89.94\%$. 
For seismic attribute regression, DeepLabV3 benefits more strongly from pretraining, with improvements of $5.29$~dB in envelope PSNR and $5.59$~dB in semblance PSNR. 
These results indicate that the benefits of pretrained representations are not uniform across architectures and tasks, highlighting the interaction between model design and the characteristics of the downstream problem.

Architectural differences also become evident after full adaptation. 
As illustrated by the distinct shapes of the curves in Figure~\ref{fig:radar-ft-results} and confirmed by the numerical results in Table~\ref{tab:ft-results}, no single architecture provides the strongest result across every task. 
Pretrained SFM achieves the best performance for facies, fault, and salt segmentation, whereas pretrained DeepLabV3 performs best on channel segmentation and both seismic attribute regression tasks, envelope and semblance. 
Although the differences are relatively small for some tasks, the overall performance profiles indicate complementary architectural strengths rather than a universally dominant model. 

Finally, comparison with the reported reference values shows that the fully fine-tuned models achieve competitive performance across the benchmark, matching or surpassing prior results on several tasks. 
In particular, pretrained DeepLabV3 slightly exceeds the reference for envelope computation ($40.05$ versus $39.95$~dB) and substantially improves upon the reported semblance result ($36.28$ versus $23.15$~dB). 
It also achieves a higher channel segmentation IoU ($92.57\%$ versus $86.70\%$), although this comparison should be interpreted cautiously because the reference uses a different experimental setup. 
For facies, faults, and salt segmentation, the best results remain below their respective references, indicating opportunities for further improvement. 
Overall, these findings demonstrate that general-purpose pretrained models can achieve competitive downstream performance across diverse seismic interpretation tasks, while also revealing areas where additional architectural or methodological refinements may be beneficial.

Together, Table~\ref{tab:ft-results} and Figure~\ref{fig:radar-ft-results} therefore illustrate one of the central purposes of DeepRock: identifying where pretrained models transfer effectively and where important methodological challenges remain.

\subsubsection*{HO Protocol}

\begin{figure}
  \centering
  \includegraphics[width=0.75\textwidth]{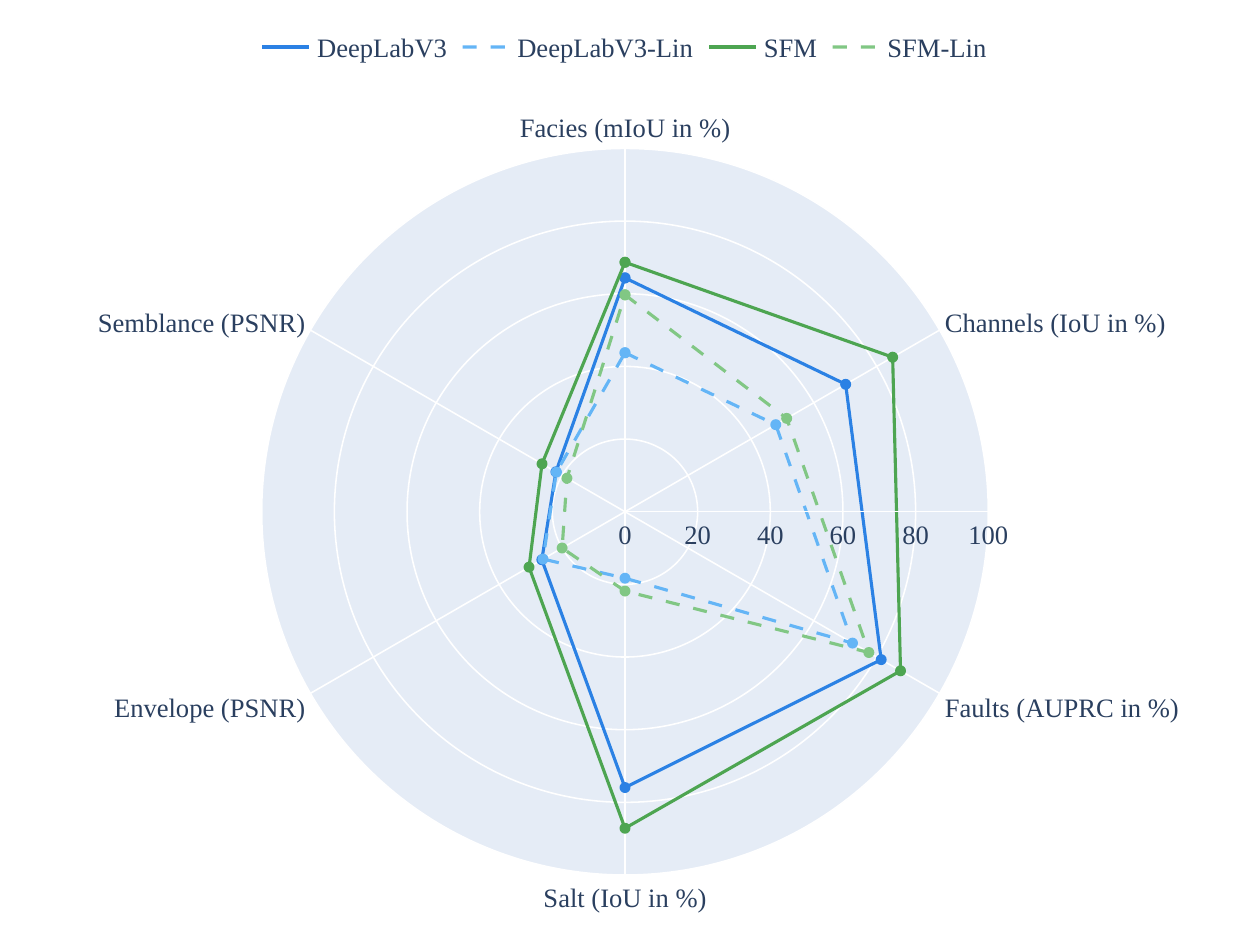}
  \caption{Radar plot summarizing model performance across the benchmark tasks under the HO protocol. The comparison includes pretrained models with either a complex decoder or a linear decoder (linear readout), highlighting the effect of pretraining and decoder complexity on downstream performance. 
  }
  \label{fig:radar-ho-results}
\end{figure}

The HO protocol evaluates the transferability of pretrained representations by freezing the backbone and optimizing only the prediction head. 
The linear head measures how directly task-relevant information can be recovered from the frozen features, whereas the task-specific decoders assess whether a more expressive head can better exploit information already encoded in the representation. 
The numerical results are summarized in Table~\ref{tab:freeze-results}, while Figure~\ref{fig:radar-ho-results} provides a complementary overview of the performance profiles obtained with each backbone and head combination.

\begin{table*}[!ht]
  \centering
    \caption{
      Performance achieved by each pretrained model on the benchmark tasks under the HO protocol. 
      For each backbone, we evaluate both a lightweight linear head and a task-specific decoder. 
      Results are reported as mean $\pm$ standard deviation over three independent runs. 
      Values in parentheses indicate the absolute performance difference relative to FT protocol with pretrained weights, using the same model architecture and head; positive values indicate an improvement under HO, whereas negative values indicate a degradation.
      \EB{Otávio, também notei que tem bastante variação nos resultados desta tabela. O que houve?}
      }
      \label{tab:freeze-results}
    \renewcommand{\arraystretch}{1.25}
    \resizebox{\textwidth}{!}{
    \begin{tabular}{lllll}
      \toprule
      \textbf{Task (metric)} & \textbf{DeepLabV3}               & \textbf{DeepLabV3-Lin}~\tnote{a} & \textbf{SFM}                     & \textbf{SFM-Lin}        \\
      \midrule
        Facies (mIoU in \%) & 64.37 $\pm$ 0.54 (-4.5) & 43.76 $\pm$ 0.19 (-23.4) & \textbf{68.67 $\pm$ 0.24 (-5.1)} & 59.70 $\pm$ 0.38 (-6.3) \\
        Channels (IoU in \%) & 70.14 $\pm$ 0.47 (-22.4) & 47.92 $\pm$ 0.07 (-44.6) & \textbf{85.07 $\pm$ 0.16 (-5.9)} & 51.39 $\pm$ 0.01 (-30.9) \\
        Faults (AUPRC in \%) & 81.42 $\pm$ 0.89 (-5.0) & 72.32 $\pm$ 0.03 (-14.5) & \textbf{87.58 $\pm$ 0.53 (-0.5)} & 77.51 $\pm$ 0.08 (-8.2) \\
        Salt (IoU in \%) & 75.92 $\pm$ 1.31 (-11.7) & 18.30 $\pm$ 0.18 (-67.8) & \textbf{87.13 $\pm$ 0.88 (-2.8)} & 21.84 $\pm$ 0.15 (-30.7) \\
        Envelope (PSNR) & 26.44 $\pm$ 0.02 (-13.6) & 26.06 $\pm$ 0.01 (-13.6) & \textbf{30.50 $\pm$ 0.08 (-7.6)} & 19.99 $\pm$ 0.25 (-9.5) \\
        Semblance (PSNR) & 21.96 $\pm$ 0.01 (-14.3) & 21.80 $\pm$ 0.01 (-14.4) & \textbf{26.38 $\pm$ 0.03 (-5.6)} & 18.45 $\pm$ 0.17 (-6.8) \\
      \bottomrule
    \end{tabular}
  }
\end{table*}

Overall, HO consistently underperforms FT, confirming that backbone adaptation remains important\EBADD{, specially when the prediction head is a linear model}. 
However, the degradation varies considerably across architectures, tasks, and heads. 
In several segmentation tasks, task-specific decoders retain performance relatively close to FT, indicating that the frozen representations already encode substantial task-relevant information that can be recovered without updating the backbone. 
This behavior is also visible in Figure~\ref{fig:radar-ho-results}, where the curves associated with task-specific heads generally extend beyond their linear-head counterparts, particularly along the segmentation axes.

The prediction head has a strong influence on the observed transferability, although its impact differs between architectures and tasks. 
For SFM, the task-specific heads substantially outperform the linear head across all evaluated tasks. 
In segmentation, PUP provides the largest improvements for channels and salt, where IoU increases from $51.39\%$ to $85.07\%$ and from $21.84\%$ to $87.13\%$, respectively. Similar improvements are observed for facies segmentation and fault detection. For seismic attribute regression, the MLP head also provides substantial gains, improving envelope PSNR from $19.99$ to $30.50$~dB and semblance PSNR from $18.45$ to $26.38$~dB. The separation between the SFM and SFM-Lin. curves in Figure~\ref{fig:radar-ho-results} reinforces that the frozen SFM representations contain task-relevant information that cannot be fully recovered through a linear readout. These findings highlight the importance of prediction-head capacity for effectively exploiting frozen representations across both segmentation and regression tasks.

DeepLabV3 exhibits a similar dependence on prediction-head complexity for segmentation tasks, with ASPP consistently outperforming its linear head. 
The improvements are particularly pronounced for channels and salt, where IoU increases by $22.22$ and $57.62$ percentage points, respectively. 
However, a different behavior emerges for seismic attribute regression. 
Although the MLP regression head also outperforms the linear head, the improvements are marginal, corresponding to only $0.38$~dB for envelope and $0.15$~dB for semblance. 
This contrasts with SFM, for which the MLP head provides substantially larger improvements on both tasks. 
These differences suggest that the effectiveness of nonlinear prediction heads depends on the representations provided by the frozen backbone, rather than solely on the additional capacity of the head.

Comparing HO with FT further reveals differences in representation transferability between the architectures. 
With task-specific heads, SFM exhibits smaller performance degradation than DeepLabV3 across five of the six tasks, with facies segmentation being the exception. 
In particular, SFM remains within $0.5$ percentage points of FT for fault detection, $2.8$ points for salt segmentation, and $5.9$ points for channel segmentation. 
In contrast, DeepLabV3 exhibits larger reductions of $5.0$, $11.7$, and $22.4$ points for these tasks, respectively. 
These results suggest that the pretrained SFM representations are more readily transferable to several geological segmentation tasks when the backbone is frozen. 
However, this difference cannot be attributed solely to backbone architecture, as the models also differ in their pretraining datasets and objectives.

Seismic attribute regression presents a different pattern. 
Both architectures exhibit substantial degradation relative to FT, indicating that backbone adaptation remains important for these tasks. 
For DeepLabV3, freezing the backbone reduces PSNR by $13.6$~dB for envelope and $14.3$~dB for semblance, whereas SFM exhibits smaller reductions of $7.6$ and $5.6$~dB, respectively. 
Despite these reductions, SFM achieves higher HO performance than DeepLabV3 on both tasks, even though DeepLabV3 obtains the best results under FT. 
This reversal indicates that the relative effectiveness of the architectures depends on whether backbone adaptation is permitted. 
Furthermore, the MLP regression head substantially improves performance over the linear head for SFM, while providing only marginal gains for DeepLabV3. 
This suggests that the frozen SFM representations contain information that can be more effectively exploited through nonlinear regression, whereas the DeepLabV3 representations benefit less from the additional capacity of the MLP head under the HO protocol.

Overall, the HO results demonstrate that the transferability of pretrained representations depends not only on the frozen backbone but also on the prediction head used to evaluate it. 
Linear probing measures how directly task-relevant information can be recovered from the representations, whereas more expressive heads can exploit information that requires additional nonlinear transformations or spatial decoding. 
The complementary patterns in Table~\ref{tab:freeze-results} and Figure~\ref{fig:radar-ho-results} highlight the distinction between information that can be recovered from frozen features and the additional benefits provided by end-to-end backbone adaptation.

Together, Table~\ref{tab:freeze-results} and Figure~\ref{fig:radar-ho-results} illustrate another central purpose of DeepRock: assessing the transferability of frozen pretrained representations, determining how effectively prediction heads of different complexity can exploit them, and quantifying the performance gains associated with task-specific backbone adaptation. 
This analysis is particularly relevant in computationally constrained scenarios, where updating the entire backbone may be impractical and optimizing only the prediction head offers a less demanding alternative. 
Moreover, linear probing provides a more direct assessment of the accessibility of task-relevant information in pretrained representations, helping distinguish the contribution of the frozen backbone from the additional capacity introduced by task-specific heads.

\subsubsection*{LS Protocol}

The LS protocol evaluates the data efficiency of each model by varying the amount of labeled data available during downstream adaptation. 
We consider extremely low-resource settings containing only 2 or 10 labeled samples, followed by progressively larger fractions of the training set. 
Both the backbone and the task-specific decoder are optimized, and all configurations receive the same optimization budget, corresponding to 10\% of the total optimization steps used by the fully supervised baseline trained on 100\% of the data for 100 epochs. 
Therefore, the point corresponding to 100\% of the training data remains part of the LS protocol and should not be interpreted as the FT result.

\begin{figure}[!htpb]
    \centering

    \begin{subfigure}{\textwidth}
        \centering
        \includegraphics[
            width=0.80\textwidth,
            keepaspectratio
        ]{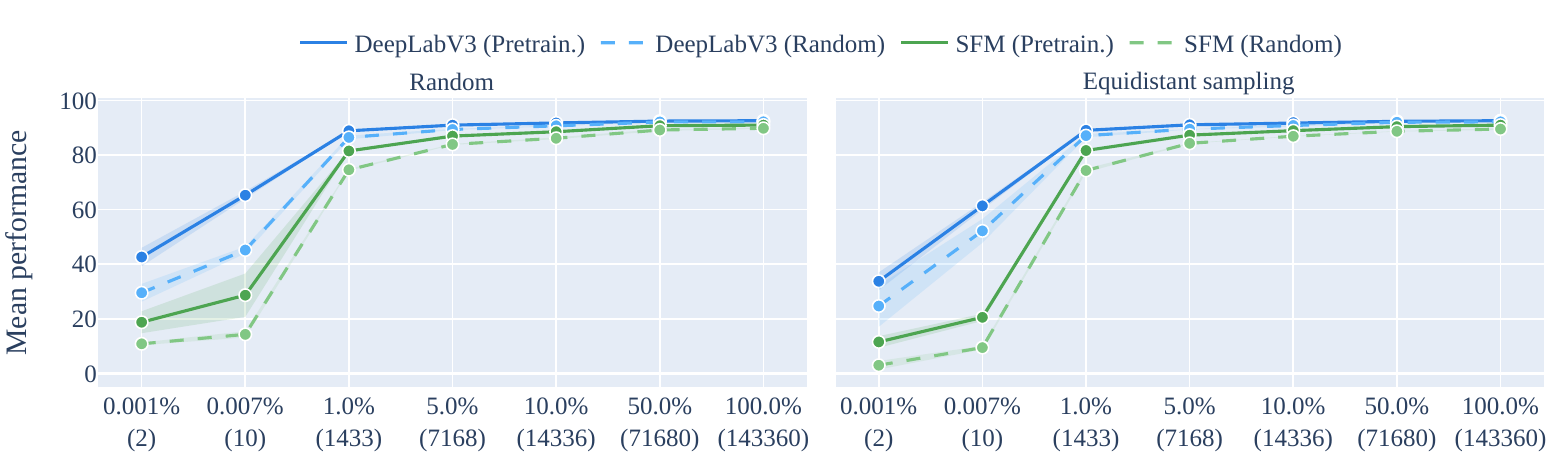}
        \caption{Channel Segmentation.}
        \label{fig:fewshot-channels}
    \end{subfigure}

    \vspace{0.5em}

    \begin{subfigure}{\textwidth}
        \centering
        \includegraphics[
            width=0.80\textwidth,
            keepaspectratio
        ]{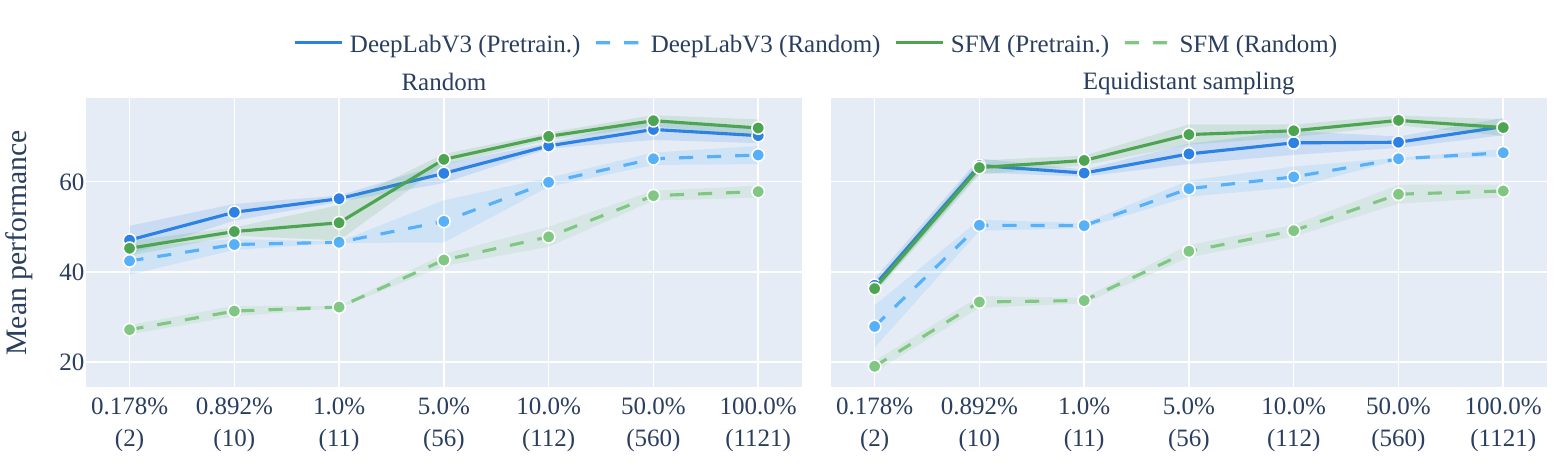}
        \caption{Facies Segmentation.}
        \label{fig:fewshot-facies}
    \end{subfigure}

    \vspace{0.5em}

    \begin{subfigure}{\textwidth}
        \centering
        \includegraphics[
            width=0.80\textwidth,
            keepaspectratio
        ]{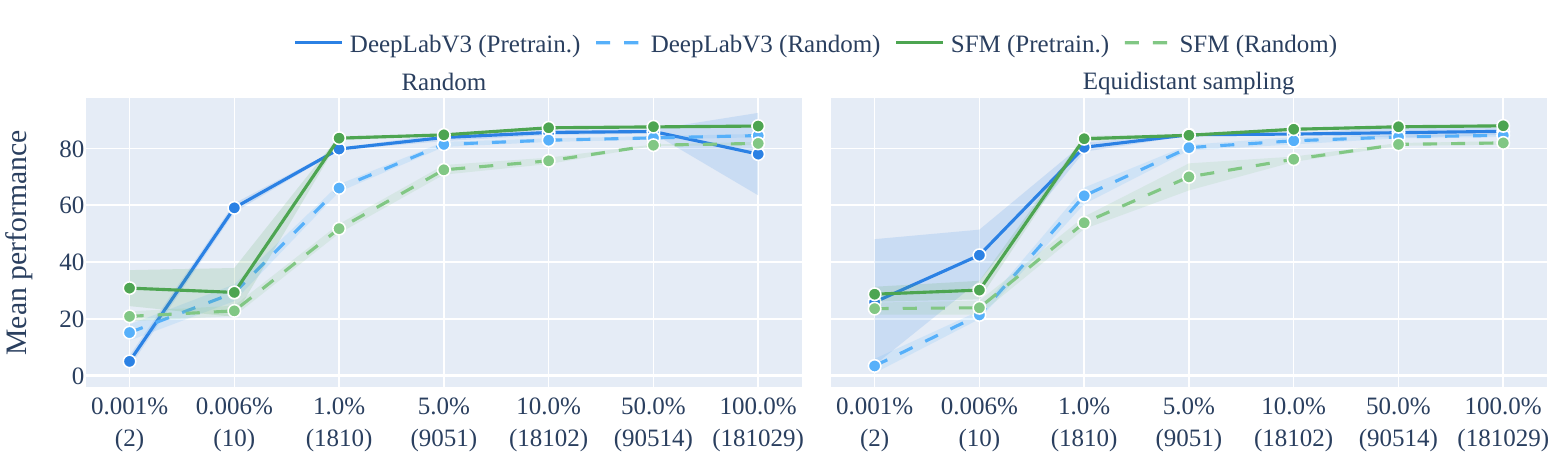}
        \caption{Fault Segmentation.}
        \label{fig:fewshot-faults}
    \end{subfigure}

    \vspace{0.5em}

    \begin{subfigure}{\textwidth}
        \centering
        \includegraphics[
            width=0.80\textwidth,
            keepaspectratio
        ]{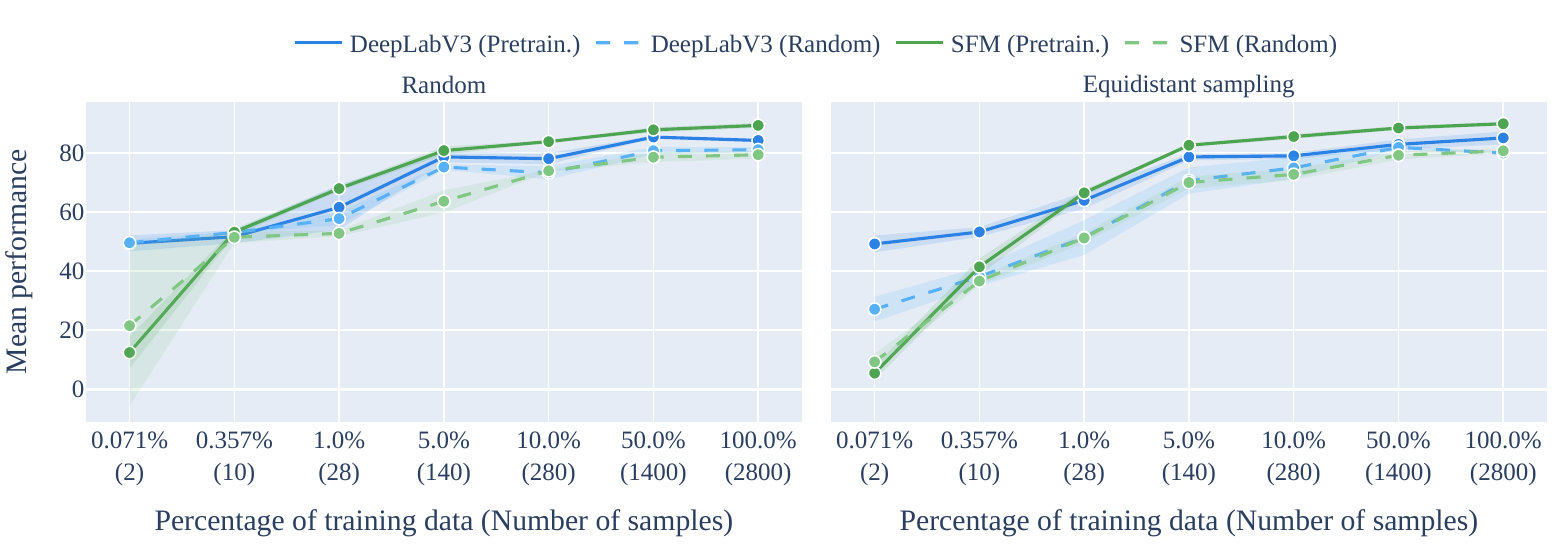}
        \caption{Salt Body Segmentation.}
        \label{fig:fewshot-salt}
    \end{subfigure}

    \caption{
      Performance across the benchmark segmentation tasks under the LS protocol. 
      Each subfigure corresponds to a different task, while its left and right panels report results obtained using random and equidistant sampling, respectively. 
      The x-axis shows the percentage of labeled training data and the corresponding effective number of samples, while the y-axis reports the task-specific evaluation metric. 
      Curves represent different model and initialization combinations, and shaded regions denote the standard deviation over three independent runs. 
      Only the task-specific decoders are considered. All supervision budgets use the same fixed number of optimization steps.
    }
    \label{fig:fewshot-all-segmentation}
\end{figure}

\begin{figure}[!htpb]
    \centering

    \begin{subfigure}{\textwidth}
        \centering
        \includegraphics[
            width=0.80\textwidth,
            keepaspectratio
        ]{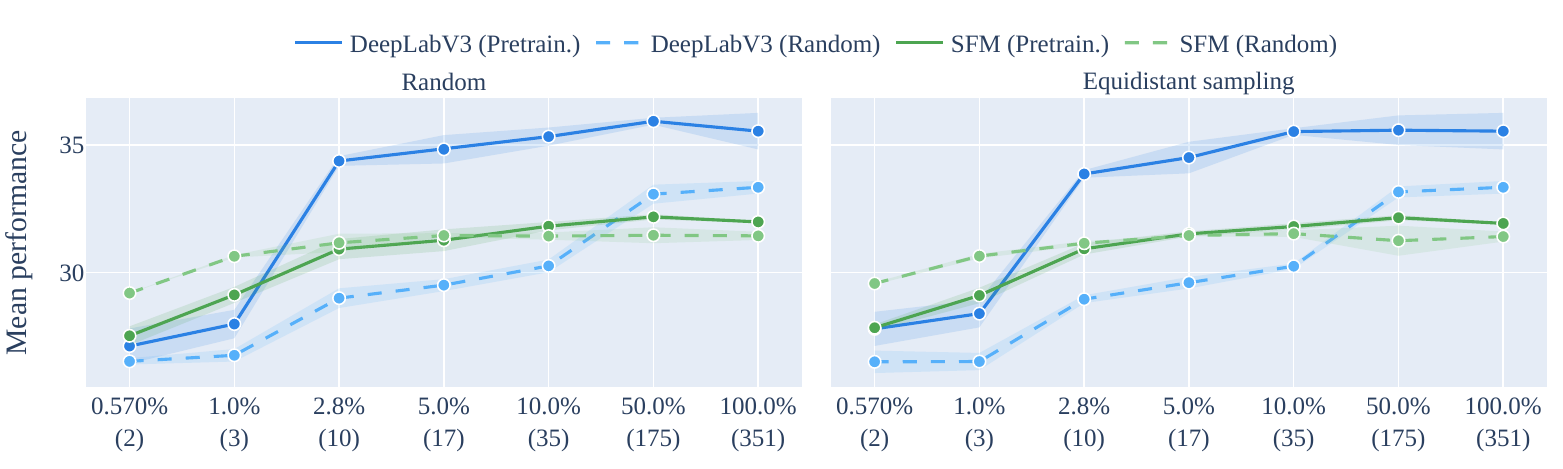}
        \caption{Envelope Computation.}
        \label{fig:fewshot-envelope}
    \end{subfigure}

    \vspace{0.5em}

    \begin{subfigure}{\textwidth}
        \centering
        \includegraphics[
            width=0.80\textwidth,
            keepaspectratio
        ]{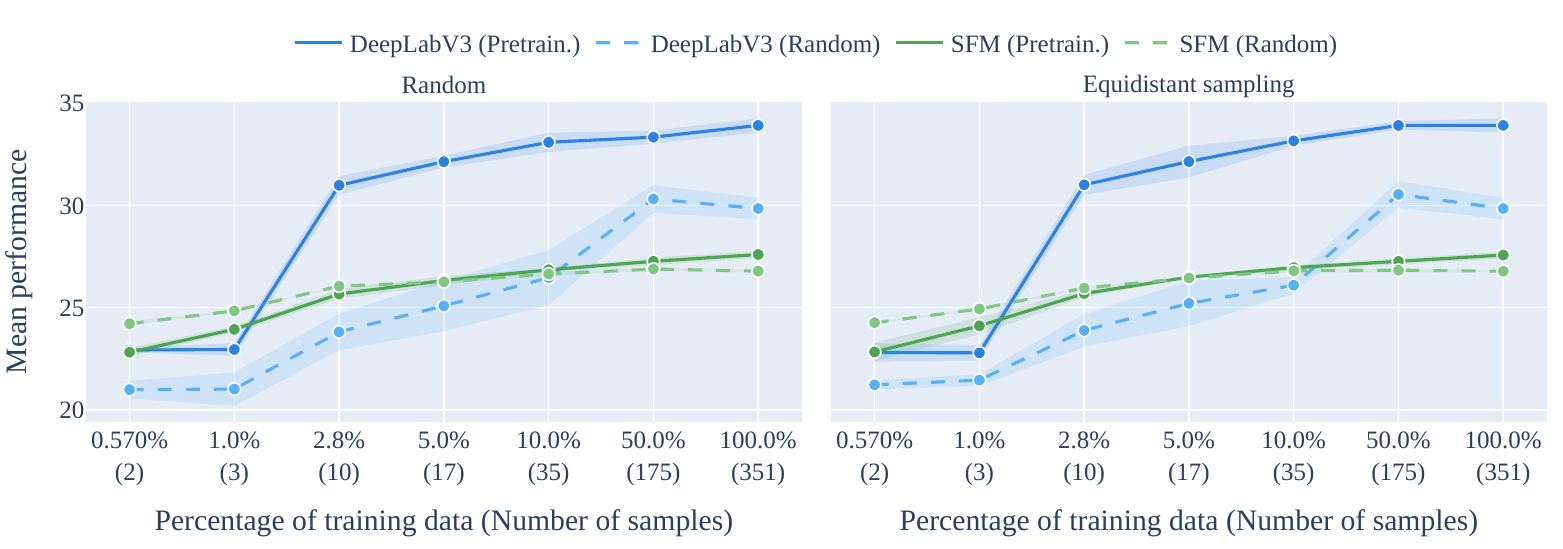}
        \caption{Semblance Computation.}
        \label{fig:fewshot-semblance}
    \end{subfigure}

    \vspace{0.7em}

    \caption{
      Performance across the benchmark regression tasks under the LS protocol. 
      Each subfigure corresponds to a different task, while its left and right panels report results obtained using random and equidistant sampling, respectively. 
      The x-axis shows the percentage of labeled training data and the corresponding effective number of samples, while the y-axis reports the task-specific evaluation metric. 
      Curves represent different model and initialization combinations, and shaded regions denote the standard deviation over three independent runs. 
      Only the task-specific decoders are considered. 
      All supervision budgets use the same fixed number of optimization steps.
    }
    \label{fig:fewshot-all-regression}
\end{figure}

We evaluate both random and equidistant sample selection. 
Random sampling provides a conventional estimate of few-shot performance, whereas equidistant sampling attempts to distribute the selected samples more uniformly throughout the dataset. 
Because equal percentages correspond to substantially different numbers of samples across tasks, comparisons should primarily be made within each task. 
For instance, 1\% represents 1,433 channel patches and 1,810 fault patches, but only 5 facies sections. 
The results are presented in Figures~\ref{fig:fewshot-channels}--\ref{fig:fewshot-salt}, for segmentation tasks, and Figures~\ref{fig:fewshot-envelope}--\ref{fig:fewshot-semblance}, for regression tasks. 

Overall, pretraining is most beneficial under the lowest supervision budgets, although its contribution is strongly dependent on the task and architecture. The effect of the sampling strategy is also task dependent: equidistant sampling improves performance in some settings, particularly facies segmentation, but does not consistently outperform random sampling. As the supervision budget increases, the two sampling strategies generally converge because they increasingly contain similar information and eventually use the complete training set.

For channel segmentation, shown in Figure~\ref{fig:fewshot-channels}, DeepLabV3 with pretrained initialization is the most robust configuration in the extreme few-shot regime, achieving approximately 43\% IoU with only two randomly selected samples and 65\% with ten samples. 
The corresponding equidistant results are slightly lower, indicating that uniformly distributing a very small number of samples does not necessarily ensure that representative channel structures are selected. A substantial increase occurs at 1\%, corresponding to 1,433 samples, where all configurations reach approximately 75\% to 90\% IoU. Performance then largely saturates, with relatively small gains beyond 5\%. 
Thus, channel segmentation requires very few samples as a fraction of the dataset, although the large number of samples represented by 1\% must be considered when interpreting this result.
This result also suggests that the SFM backbone is data hungry in this task, requiring more labeled samples to achieve competitive results regardless of pretraining.

Facies segmentation exhibits a more gradual learning curve, as shown in Figure~\ref{fig:fewshot-facies}. 
Random sampling performs better with only two samples, but equidistant sampling becomes advantageous once at least ten sections are available.
With ten samples, for example, pretrained SFM reaches approximately 63\% mIoU under equidistant sampling, compared with approximately 49\% under random sampling. 
The pretrained SFM becomes the strongest configuration at moderate and large budgets, reaching approximately 72\% to 73\% mIoU with 50\% to 100\% of the data. 
In contrast, the randomly initialized SFM remains substantially weaker. 
These results indicate that multiclass facies segmentation benefits both from pretraining and from selecting sections that provide broader coverage of the dataset.

For fault segmentation, Figure~\ref{fig:fewshot-faults} demonstrates a particularly strong effect of pretraining. 
Performance is generally low with only two or ten samples, although pretrained DeepLabV3 reaches approximately 59.1\% AUPRC with ten randomly selected patches. 
At 1\%, both pretrained models increase sharply to approximately 83\% AUPRC, whereas the randomly initialized configurations remain considerably lower. 
The pretrained curves subsequently saturate near 83\% to 87\%, while the random initializations continue to benefit from additional data but do not completely close the gap. 
Random and equidistant sampling produce similar results after 1\%, suggesting that the availability of a sufficient number of fault-containing patches is more important than their distribution along the dataset. 

Salt segmentation, presented in Figure~\ref{fig:fewshot-salt}, is highly sensitive to sample selection in the extreme few-shot regime. 
Random sampling produces stronger results for several configurations with two or ten samples, whereas equidistant sampling performs substantially worse for the randomly initialized models. 
The large variability observed for SFM at the smallest budgets further indicates that performance depends strongly on whether the selected images contain representative salt structures. 
Once 1\% to 5\% of the data is available, performance increases rapidly, with both pretrained models exceeding approximately 80\% IoU at 5\%. 
Pretrained SFM achieves the strongest results at larger budgets, approaching 90\% IoU. 
The difference between sampling strategies becomes small after 5--10\%, showing that sample composition is most critical when only a handful of labeled images are available.

The two seismic attribute regression tasks exhibit relatively smooth learning curves and smaller performance variations across data budgets compared with the segmentation tasks. 
For both envelope and semblance computation, pretrained DeepLabV3 consistently achieves the highest performance, demonstrating a substantial advantage over its randomly initialized counterpart, particularly in the most data-constrained settings. 
As shown in Figure~\ref{fig:fewshot-envelope}, pretrained DeepLabV3 already reaches approximately $34$~dB PSNR with only three labeled samples, gradually improving toward $36$~dB as additional data become available. 
A similar trend is observed for semblance computation in Figure~\ref{fig:fewshot-semblance}, where pretrained DeepLabV3 achieves strong performance with only two samples and approaches its maximum performance of $33.9$~dB as additional data become available. 
In contrast, the remaining configurations exhibit more gradual improvements, with randomly initialized DeepLabV3 generally ranking second. 
Interestingly, SFM displays a different response to pretraining: its randomly initialized variant outperforms the pretrained counterpart at lower data budgets, whereas the pretrained model becomes more competitive and eventually surpasses it as the amount of labeled data increases. 
Regarding sample selection, random and equidistant strategies yield broadly comparable results, with negligible differences at the smallest budgets and only modest variations at intermediate budgets. 
Overall, these findings suggest that seismic attribute regression can achieve relatively strong performance with limited labeled data under the current protocol, particularly when using pretrained DeepLabV3. 
However, the contrasting behavior of the two architectures indicates that the benefits of pretraining are architecture-dependent, with DeepLabV3 exhibiting substantially greater data efficiency than SFM in these tasks.

The LS results demonstrate that none of the explored models or sample-selection strategies are universally optimal. 
Pretrained DeepLabV3 is generally the most robust configuration with only two or ten samples. 
In contrast, pretrained SFM becomes highly competitive or superior once moderate supervision is available for facies, fault, and salt segmentation, but does not provide the same benefit for seismic attribute computation. 
This result likely stems from the SFM backbone's higher capacity, which makes it more prone to overfitting in low-data regimes.
Also, equidistant sampling is particularly beneficial for datasets derived from a single seismic volume, such as the facies benchmark, where neighboring samples are highly correlated and uniformly distributing the labeled examples increases coverage of distinct geological structures. 
In contrast, datasets composed of independent images or extracted patches benefit less from this strategy, as spatially distributed selection does not necessarily improve class balance or geological diversity.

The LS protocol therefore provides direct evidence for both the data-efficiency and task-affinity research questions. 
Pretraining can substantially reduce the amount of labeled data required for some tasks, but its benefits depend on the relationship between the pretrained representation, downstream objective, model architecture, and sampling strategy. 
Moreover, the results demonstrate that the way labeled samples are selected can be as important as the supervision budget itself, particularly for datasets exhibiting strong spatial correlation. 
Reporting multiple supervision budgets and sampling strategies is therefore essential to obtain robust conclusions and avoid results that depend on a single, potentially unrepresentative few-shot subset.

Together, the LS results illustrate another central purpose of DeepRock: to quantify how much task-specific supervision is required for pretrained representations to transfer effectively. 
By systematically varying the supervision budget and sample-selection strategy, the LS protocol reveals the data efficiency and robustness of different architectures and pretraining strategies under realistic low-label scenarios. 
This enables researchers to identify models and fine-tuning strategies that not only achieve strong fully supervised performance, but also adapt reliably when labeled seismic data are scarce, a common setting in practical seismic interpretation workflows.

\subsubsection*{Discussion}


The FT, HO, and LS protocols illustrate the complementary analyses enabled by DeepRock. 
The comparison between FT and HO separates representation quality from adaptation capacity: strong HO performance indicates that task-relevant information is already encoded in the pretrained representation, whereas the remaining gap to FT quantifies the benefit of end-to-end backbone adaptation. 
The LS protocol extends this analysis by measuring how these representations behave under limited supervision, revealing whether pretraining reduces the amount of labeled data required to reach competitive performance.

The results show that transferability and data efficiency are both strongly task dependent. 
Some tasks, such as channel, salt, and fault segmentation, benefit substantially from pretrained representations, particularly when expressive task-specific decoders are used. 
In these cases, strong performance can often be recovered with only a fraction of the available training data. 
Other tasks, especially seismic attribute computation, are influenced more strongly by architectural biases than by the seismic foundation-model initialization itself. 

The LS experiments further demonstrate that few-shot performance depends not only on the number of labeled samples, but also on how those samples are selected. 
Equidistant sampling improves performance in settings where broader dataset coverage is beneficial, most notably facies segmentation, but does not consistently outperform random sampling across all tasks. 
This indicates that spatial or sequential coverage alone is not sufficient to guarantee representative subsets, particularly when class occurrence, geological diversity, and label sparsity are unevenly distributed. 
Consequently, few-shot conclusions based on a single sampling strategy or supervision budget may provide an incomplete view of model data efficiency.

Architectural families also exhibit complementary behavior rather than a universally superior ranking. 
SFM generally preserves a larger fraction of its FT performance under HO and becomes highly competitive at moderate supervision levels for several segmentation tasks. 
DeepLabV3, in contrast, is often more robust in the most extreme low-data regimes and performs particularly well on seismic attribute computation. 
However, these differences should not be attributed exclusively to architecture, since the evaluated models were pretrained using different objectives and datasets. 
Fully isolating architectural effects would require controlled experiments under matched pretraining conditions.

More importantly, all of these conclusions are obtained under shared data splits, preprocessing pipelines, optimization budgets, prediction heads, and evaluation metrics. 
By reducing common sources of experimental variation, DeepRock enables performance differences to be attributed more reliably to pretrained representations, architectural design, decoder capacity, adaptation strategy, supervision level, and sample-selection policy. 
This standardized evaluation framework is therefore essential for systematically addressing the research questions outlined in Section~\ref{sec:possible-questions} and for supporting reproducible progress in seismic foundation model development.

\section{Limitations and Future Directions}

DeepRock is intended as a unified and extensible benchmark for seismic foundation models rather than a definitive evaluation framework covering every aspect of seismic interpretation. The current release establishes standardized datasets, tasks, protocols, and baselines while intentionally prioritizing reproducibility, accessibility, and comparability. Consequently, several limitations remain and naturally motivate future extensions of the benchmark.

\subsection*{Cross-domain generalization}

The current benchmark evaluates models primarily under an in-domain setting, where training, validation, and test samples are drawn from the same dataset. This protocol enables controlled comparison across foundation models and adaptation strategies, but does not assess robustness to distribution shifts caused by differences in geological settings, acquisition systems, processing workflows, or interpretation practices.

Foundation models are expected to provide representations that transfer across multiple downstream tasks. Their practical value, however, would be even greater if these representations also generalized across domains of same task, allowing the same pretrained model to remain effective when applied to seismic data from different surveys or acquisition conditions. Several recent benchmarks have investigated this complementary aspect of generalization for individual tasks, including seismic facies segmentation~\cite{canguccu2025principled}, fault detection~\cite{quesada2025large}, and waveform inversion~\cite{deng2022openfwi,feng2023efwi}.

These efforts complement DeepRock: while they primarily evaluate robustness across domains within a given task, DeepRock focuses on cross-task transfer of foundation-model representations under standardized datasets, preprocessing, metrics, and adaptation protocols. Future versions of DeepRock should combine these two perspectives by incorporating standardized protocols for domain adaptation, domain generalization, and continual adaptation, enabling joint assessment of cross-task transferability and cross-domain robustness.



\subsection*{Three-dimensional interpretation}

Although several datasets originate from 3D seismic surveys, the current benchmark focuses exclusively on 2D interpretation tasks. This design substantially reduces computational requirements while allowing a common evaluation protocol across all datasets and model families.

However, many modern seismic interpretation methods explicitly exploit volumetric context using 3D convolutional networks, transformer architectures, or hybrid spatial-temporal representations. Extending DeepRock with standardized native 3D benchmarks would enable evaluation of methods that leverage inter-slice continuity and volumetric geological structures, providing a more comprehensive assessment of foundation models for seismic interpretation.

\subsection*{Representative rather than state-of-the-art baselines}

The baseline models included in DeepRock were selected to represent diverse architectural families rather than to maximize performance on each individual task. This design facilitates fair and consistent comparisons across classification, segmentation, regression, and reconstruction problems while keeping the computational cost of the benchmark manageable.

Consequently, the reported results should be interpreted as reproducible reference baselines rather than estimates of the best achievable performance. As new foundation models, adaptation strategies, and task-specific architectures emerge, the benchmark can be naturally extended with additional baselines while preserving the standardized evaluation protocols.

\subsection*{Fixed evaluation splits}

DeepRock adopts fixed training, validation, and test partitions to maximize reproducibility and ensure that all methods are evaluated under identical experimental conditions. Using standardized splits eliminates variability introduced by different random partitions, facilitates direct comparison across independent studies, and enables reproducible benchmarking as new models and adaptation techniques are developed.

An additional advantage of this design is the clear separation between model development and final evaluation. The dedicated validation set supports hyperparameter tunning, model selection, early stopping, and ablation studies without risking information leakage into the test set, ensuring that the reported test performance remains an unbiased estimate of generalization.

The primary trade-off is that the current benchmark does not support cross-validation protocols, which can provide complementary estimates of performance variability, particularly for smaller datasets. However, repeated cross-validation also complicates reproducibility and substantially increases the computational cost of benchmarking large foundation models. 

\subsection*{Active learning and interactive annotation}

The current benchmark assumes fixed annotated datasets and does not evaluate iterative annotation strategies. In practice, seismic interpretation is often an interactive process in which experts progressively annotate new structures while machine learning models assist the interpretation workflow.

Future versions of DeepRock could incorporate standardized active learning protocols in which models iteratively identify the most informative samples for annotation. Such protocols would enable systematic investigation of annotation efficiency, labeling cost, uncertainty estimation, and human-AI collaboration, ultimately supporting the development of models that achieve competitive performance with substantially fewer expert annotations.



\section{Conclusion}
\label{sec:conclusion}

This work introduced DeepRock, a standardized benchmark for the systematic evaluation of seismic foundation models across diverse interpretation tasks. By unifying datasets, preprocessing pipelines, evaluation metrics, adaptation protocols, and representative baseline models, DeepRock addresses a longstanding challenge in the field: the difficulty of performing fair, reproducible, and comprehensive comparisons between foundation models developed under heterogeneous experimental settings.

Beyond providing benchmark datasets and baseline results, DeepRock establishes a common experimental framework for studying fundamental questions in seismic foundation model development. 
Its standardized protocols enable controlled investigation of representation quality, transferability, adaptation strategies, architectural design, data efficiency, and the impact of different pretraining approaches across multiple seismic interpretation problems. In this way, the benchmark serves not only as an evaluation suite but also as a research platform for understanding the factors that govern successful transfer learning in geoscience.

The technical validation demonstrates that the proposed protocols successfully distinguish differences in representation quality and adaptation capability across representative convolutional and transformer-based architectures. More importantly, the experiments illustrate how standardized evaluation can reveal complementary strengths and limitations of different model families while ensuring that performance comparisons are attributable to methodological differences rather than inconsistencies in datasets or experimental protocols.

DeepRock is not intended to identify universally optimal models or establish state-of-the-art performance for individual tasks. Instead, it provides a reproducible foundation upon which future methods can be developed, compared, and analyzed under consistent conditions. 

We hope that DeepRock will foster more rigorous and transparent evaluation practices within the seismic interpretation community, accelerate the development of transferable foundation models, and promote reproducible research through a common benchmark that enables meaningful comparison across future methods and studies.

\section*{Acknowledgment}

AI tools were used to improve the readability of this paper. In particular, ChatGPT recommendations were used to edit all sections of the manuscript for grammar, clarity, and readability.

\bibliographystyle{unsrt}  
\bibliography{references}  
\end{document}